\documentclass[aps,pre,twocolumn,groupedaddress,showkeys]{revtex4-2}
\usepackage{graphicx,caption}
\usepackage{multirow}
\usepackage{dcolumn}% Align table columns on decimal point
\usepackage{bm}% bold math
\usepackage{xurl}
\PassOptionsToPackage{hyphens}{url}
\usepackage{hyperref}% add hypertext capabilities
\usepackage{float}
\usepackage{placeins}
\DeclareUnicodeCharacter{200B}{\hskip 0pt}
\begin{document}
\title{Modeling DNA in Concentrated Salt Solutions: Impact of the Ion Force Field}
\author{Ivan A. Strelnikov}
\email{strlnkv@chph.ras.ru}
\author{Elena A. Zubova}
\email{zubova@chph.ras.ru}
\affiliation
{N.N. Semenov Federal Research Center for Chemical Physics, Russian Academy of Sciences, 4 Kosygin Street, Moscow 119991, Russia}
%\date{\today}
\begin{abstract}
\noindent
Counterions in ionophores are an integral part of non-canonical A and C forms of DNA. To analyze transitions into these forms in concentrated aqueous salt solutions, the choice of the solvent force field is critical. In force fields commonly used in classical molecular dynamics, interactions between charged particles are significantly overestimated. Consequently, simulated ion activity (and solution osmotic pressure) proves much lower than experimental values. Interaction with such a solution can lead to DNA duplex behavior that also deviates from experiment. To address the overestimation of cation-anion attraction, several approaches have been proposed, and corresponding force fields have been developed. We modeled concentrated solutions of LiCl, CsF, lithium acetate, and lithium dimethyl phosphate with seven force fields. We compared with the experimental data, first, the osmotic pressure of aqueous LiCl, CsF, and lithium acetate solutions, and, second, the number of direct contacts between Li+ cations and dimethyl phosphate anions. The case of monatomic ions demonstrated that, in addition to the inaccuracy of ion-ion potentials, unphysical ion-water interactions can also cause errors in reproducing osmotic pressure. For lithium acetate and lithium dimethyl phosphate, following the Lorentz-Berthelot combining rules proved inadequate for all the force fields without charge scaling: the salt either crystallizes or exhibits a severely underestimated osmotic pressure. Furthermore, all dimethyl phosphate anions form direct contacts with lithium ions, whereas the experimental fraction of such anions is 27\%. Modifying ion-ion interactions to reproduce the experimental osmotic pressure of lithium acetate results in an almost complete absence of direct contacts between cations and anions. With two force fields representing these two limiting cases of interactions between cations and DNA phosphate groups, we simulated a DNA duplex in a concentrated LiCl solution. With an excessive number of direct contacts between Li$^+$ ions and DNA phosphates, the DNA helix untwisted and adopted an A-like form. In the absence of the direct contacts, the DNA helix overtwisted and transitioned to a C-like form, which is consistent with experimental findings.
%\begin{figure}[h]
%\begin{center}
%\includegraphics[width=0.2\linewidth]{fig-TOC}
%\end{center}
%\end{figure}
\end{abstract}
% insert suggested keywords - APS authors don't need to do this
\maketitle
\section{Introduction}
\label{section-Intro}
\rm 
\noindent
When interacting with proteins, DNA undergoes severe deformation, which occurs through changes in the backbone torsion angles. This is possible because the torsional energy profile of the DNA sugar-phosphate backbone has several local minima (for a review, see, e.g., \cite{2021-we-PDB}). As a result, the DNA helix can adopt various geometric forms depending, first, on its nucleotide sequence and, second, on its environment (alcohol fraction, salt type and concentration in aqueous solution; humidity and buffer composition in fibers, films, and gels) \cite{2023-DNA-review-we}.

In crystalline DNA fibers, X-ray diffraction studies have revealed several conformations of the DNA helix characterized by different twist angles, \textit{Twist} (the rotation angle of one base pair relative to the preceding one along the helix axis). The canonical B form is defined by $\textit{Twist}=36^{\circ}$ (corresponding to \textit{Nt}=10 base pairs per helical turn). In solution, DNA is significantly untwisted (see Table 3 in \cite{1995-NMR-A-like-B-form-Ulyanov}): $\textit{Twist}=35.3^{\circ}\pm 4.2^{\circ}$ ($\textit{Nt}=10.20$) versus $36.1^{\circ}\pm 5.2^{\circ}$ in the crystal. Apparently, the increase in \textit{Twist} by $0.7^{\circ}$ from $35.3^{\circ}$ to $36^{\circ}$ is required for optimal crystal packing.

In dry fibers of the lithium salt of natural DNA at a reduced relative humidity of 44\%, a form with a slightly larger \textit{Twist} angle was first observed \cite{1958-Hamilton-C-0,1960-Hamilton-C-I} and designated as the C form. Compared to the B form, the C form exhibits two additional reflections on the diffraction pattern. In the C-DNA helix, the $\textit{Slide}$ parameter is larger and $\textit{Roll}$ is smaller than in the B form. Depending on experimental conditions, the minimum difference in the \textit{Twist} angle between the B and C forms in the crystal is $1.1^{\circ}$ (at 75\% relative humidity), the average difference is $1.9-4^{\circ}$ (see Table 1 in \cite{1961-Hamilton-C-III}), and the maximum is $9.5^{\circ}$ \cite{1980-Zimmerman-C-DNA}, although the latter was observed under specific conditions and is more characteristic of the D form of the synthetic polymer $\text{[poly(dA-dT)]}_2$ \cite{1963-DB-Davies,1974-Pur-Pyr-fibers-Arnott,1991-polyAT-fibers-Premilat}.

Spectroscopic "markers''{} of the C form (characteristic bands in IR or Raman spectra and the circular dichroism (CD) spectrum) were phenomenologically established under the assumption that DNA takes the C form under "similar''{} conditions (low water activity) in fibers, films, and solutions. In \cite{1970-A-C-unoriented-films-CD}, a spectrum with CD close to zero around 275 nm was assigned to the C form. This spectrum is observed in films of the lithium salt of natural DNA at 75\% relative humidity - and in an aqueous solution of natural DNA at a high concentration of almost any salt \cite{1973-Ivanov-CD-A-B-C}. DNA in nucleosomes yields a similar spectrum \cite{1979-CD-nucleosomes-C-form}.

As the salt concentration in solution increases, the magnitude of the positive CD band $\sim$275~nm decreases to zero, and the \textit{Twist} angle of the DNA helix (nonlinearly) increases. The change in the \textit{Twist}, $\Delta Tw$, was measured in \cite{1979-CD-nucleosomes-C-form}, and more recently in two other studies \cite{2024-Mazur-C-DNA,2026-Storm-LiDNA-Tweezers} using different experimental methods. The results were as follows. For LiCl at a concentration of $\sim$6~M, two different methods from \cite{1979-CD-nucleosomes-C-form} yielded $\Delta Tw_{1,1}=0.76^{\circ}\pm 0.04^{\circ}$ and $\Delta Tw_{1,2}=0.77^{\circ}\pm 0.08^{\circ}$, Mazur, Maaloum, and Gladyshev obtained $\Delta Tw_{2}=1.6\pm 0.15^{\circ}$ \cite{2024-Mazur-C-DNA}, and Schwierz, Lipfert, and co-workers reported $\Delta Tw_{3}=0.69^{\circ}\pm 0.05^{\circ}$ \cite{2026-Storm-LiDNA-Tweezers}.

Baase and Johnson \cite{1979-CD-nucleosomes-C-form} and Schwierz, Lipfert, and co-workers \cite{2026-Storm-LiDNA-Tweezers} concluded that in concentrated salt solutions, as well as in nucleosomes, the DNA conformation represents a minor modification of the B form that is unrelated to the crystallographic C form. More interestingly, Schwierz, Lipfert, and co-workers proposed a molecular mechanism for the overtwisting of the DNA helix in salt solution and suggested a reason why the \textit{Twist} angle cannot increase by more than $\sim$0.8$^{\circ}$. The authors based their conclusions on molecular dynamics (MD) simulations of a 33-base-pair DNA duplex, relying heavily on the observation that in their simulations, even at moderate LiCl concentrations, at least one Li$^+$ ion was located in the first coordination sphere (CS) of each phosphate oxygen, OP1 and OP2. 

When modeling a DNA molecule in a concentrated salt solution, choosing an appropriate force field for interactions between ions and DNA charges is critical. The conformational dynamics (untwisting or overtwisting of the helix, i.e., transitions to the A and C forms \cite{2023-DNA-review-we}) of a DNA duplex depends not only on the force field for the DNA itself \cite{2023-CBA-test-we}, but also on the force field for the solvent (water and ions), since ions are an integral part of the complex of non-canonical A and C forms of DNA \cite{2025-ionophores-we}. In classical molecular dynamics (MD), forces acting between charged particles in solution are most often overestimated due to the lack of electronic polarization. Consequently, the simulated osmotic pressure and saturation concentration of salt solutions are substantially lower than experimental values \cite{2018-CUFIX-review,2020-LJ-for-solubility}. The overestimation of charge-charge interactions is also well documented for proteins (see, e.g., \cite{2020-charge-scaling-for-electronic-polarization}).

When DNA is placed in a concentrated salt solution, overly strong interactions between salt ions lead to salt clustering which impairs interactions between salt cations and DNA phosphates. Consequently, water is expelled toward the DNA, so water activity remains high. One would also expect that inadequate interactions between salt cations and charged DNA atoms can cause over- or underpopulation of certain DNA ionophores. As a result, DNA may transition into a conformation not observed experimentally, with the outcome also depending on the choice of the force field for the DNA itself.

To correct interactions between charged particles in the framework of classical MD, several approaches have been proposed: (1) modifying the functional form of ion-ion interaction potentials \cite{2021-Li-Merz-ions}; (2) including salt solubility in water in the target function during parameterization while preserving the Lorentz-Berthelot (LB) combining rules \cite{2020-LJ-for-solubility,2022-chaotropes-in-Madrid}; (3) increasing (or, occasionally, decreasing) interionic repulsion by departing from the LB combining rules (the NBFIX correction \cite{2018-CUFIX-review}); and, finally, (4) charge scaling (reducing the magnitude of charges or redistributing them across the molecule) \cite{2020-charge-scaling-for-electronic-polarization,2022-new-Amber-for-complexes,2022-chaotropes-in-Madrid,2025-Puyo-Fourtine-DNA-ECC-OL15}.

The aim of the present work is to investigate the effect of the solvent force field on the geometry of the DNA helix in a concentrated salt solution. Preliminarily, we study the osmotic pressure of concentrated salt solutions using several force fields (see the list in Table~\ref{table-ff}). After this, we perform simulations of two different systems. First, we consider a dimethyl phosphate salt, for which cation coordination with the oxygen atoms of the phosphate groups can be compared with experimental data \cite{2011-christian-DMP-Ion-Raman,2019-schauss-DMP-2D-IR-AbIni}. Second, we examine the DNA duplex itself, whose degree of twisting (angle \textit{Twist}) in salt solutions depends on the salt type and concentration. The strongest twisting of natural DNA is induced by lithium salt \cite{2026-Storm-LiDNA-Tweezers}, which we therefore select for our tests.

As the salt concentration in solution increases, a DNA duplex can undergo both untwisting (\textit{Twist} decreases, the conformation shifts toward the A form, and the duplex partially or completely transitions into the A form) or overtwisting (\textit{Twist} increases, the conformation shifts toward the C form, or the duplex transitions into the C form). The direction of this shift depends on both the fraction of G:C base pairs and the base-pair step sequence in the duplex (see, e.g., Table~1 in \cite{2023-CBA-test-we}). Natural DNA with a random base-pair sequence always undergoes overtwisting, although to a lesser extent when the G:C content is high and to a greater extent when the A:T content is high (see Figure~1 in \cite{2009-Kypr-CD-review} for DNA with 72\%, 42\%, and 33\% G:C pairs). As a model system, we chose the 33-base-pair duplex (51.5\% G:C) (5'-GA\-GA\-TG\-CT\-AA\-CC\-CT\-GA\-TC\-GC\-TG\-AT\-TC\-CT\-TG\-GAC-3')$\cdot$\-(5'-GTC\-CA\-A\-G\-GA\-AT\-CA\-GC\-GA\-TC\-AG\-G\-GT\-TA\-GC\-AT\-CTC-3'), which was earlier simulated in \cite{2026-Storm-LiDNA-Tweezers}.

We analyze the geometry of this 33-mer in a concentrated LiCl solution within the OL24 force field \cite{2025-OL24}, which allows for the existence of B-family DNA conformations (with a large \textit{Twist} angle), the A form (with a small \textit{Twist} angle), as well as the left-handed Z-form. For the solvent, we test two different force fields: in one, Li$^+$ ions form strong direct contacts with the OP1 and OP2 oxygens of DNA phosphates (as in the force field used in \cite{2026-Storm-LiDNA-Tweezers}), whereas in the other, they completely avoid such contacts. We also compare our results with the behavior of the 33-mer simulated using a B-philic DNA force field, in which Li$^+$ ions prefer direct contacts with DNA phosphates~\cite{2026-Storm-LiDNA-Tweezers}.
\section{Choosing a Solvent Force Field for DNA Modeling}
\label{section-Results}
\noindent
We tested several force fields for ions and water (for simulation details, see Section~\ref{section-Methods}). Table~\ref{table-ff} summarizes the main features of each force field; we elaborate on some of them below.
\begin{table*}
\fontsize{10pt}{10pt}\selectfont
\caption{\small The force fields considered in this work
\label{table-ff}
}
\begin{tabular}{|lll|}
\hline 
\multicolumn{3}{|l|}{}\\[-6pt] 
Notation in this work       &  Force field                                                                                                                & Features \\
\hline
\multicolumn{3}{|l|}{}\\[-6pt] 
MS+TIP3P                                   & water TIP3P \cite{1983-TIP3P-article}, ions from Ref. \cite{2018-Mamatkulov-Schwierz}  &  $a_{cc}$ is in the target function \\
                                         & (Mamatkulov-Schwierz)                                                                                               &                                                   \\
\hline
\multicolumn{3}{|l|}{}\\[-6pt] 
JC+TIP3P               & water TIP3P \cite{1983-TIP3P-article}, ions from Ref. \cite{2008-Young-Cheatham-ions} & parametrization also takes into account  \\
           &  (Joung-Cheatham)            &  lattice energy and lattice constant\\
           &                                             &  of salt crystals \\           
%{lattice energy и lattice constant}
\hline
\multicolumn{3}{|l|}{}\\[-6pt]                       
JC+NBFIX+TIP3P         & water TIP3P \cite{1983-TIP3P-article}, ions from Ref. \cite{2008-Young-Cheatham-ions},  & Lorentz–Berthelot rules are discarded \\
                           & NBFIX correction from Ref. \cite{2012-parametrization-DNA-ions}, NBFIX & to reproduce \\
                          &  for CsF was derived in this work\footnotemark[1] & the solution osmotic pressure \\                         
\hline
\multicolumn{3}{|l|}{}\\[-6pt] 
Loche et al.+SPC/E     & water SPC/E \cite{1987-SPC},& $a_{cc}$ is in the target function; simultaneous \\
 & ions from Ref. \cite{2021-Loche-TrsFF, 2024-Duenas-Herrera-MonovIon}  & LJ parameterization for multiple ions\\
    &   & preserving the Lorentz-Berthelot combi-\\ 
    &   & ning rules for improved transferability;\\
    &   &  the rules are bypassed for KF and CsF\\         
\hline
\multicolumn{3}{|l|}{}\\[-6pt]                       
Li-Merz 12-6-4  & water OPC \cite{2014-OPC}, & 12-6-4 non-bonded interaction potential; \\
+OPC   & ions 12-6-4 from Ref. \cite{2021-Li-Merz-ions}  & exactly reproducing experimental values \\
             &                                                                      & of the hydration free energy\\  
             &                                                                      & and the first ion-water RDF peak position \\         
\hline
\multicolumn{3}{|l|}{}\\[-6pt]       
Li-Merz 12-6-HFE & water OPC \cite{2014-OPC}, & exactly reproducing experimental values\\
+OPC   &  ions 12-6-HFE from Ref. \cite{2021-Li-Merz-ions} & of the hydration free energy \\
\hline
\multicolumn{3}{|l|}{}\\[-6pt] 
Madrid-2019     & water TIP4P/2005 \cite{2005-TIP4P2005}, & 0.85 charge scaling; parameterized against\\
+TIP4P/2005    & ions from Ref. \cite{2022-chaotropes-in-Madrid}  & crystal, melt, and solution densities over\\
   &                                                                        &a wide concentration range; no crystalli-\\
   &                                                                        &zation at the solution saturation point \\
\hline
\end{tabular}
\footnotetext[1]{For the Cs$^+$ and F$^-$ interaction $\sigma$= 4.91\AA{}, $\varepsilon$ = 0.036981 kcal/mol.} 
%\footnotetext[2]{Для взаимодействия иона Li$^+$ с кислородом ацетата $\sigma$= 2.1503\AA{}, $\varepsilon$ = %0.147776 ккал/моль.} 
\end{table*}

In the Li-Merz 12-6-4 force field \cite{2021-Li-Merz-ions}, the non-bonded interaction potential was refined (by adding an $r^{-4}$ term) to effectively account for ion polarization upon interaction with water molecules and with each other. For both the Li-Merz force fields we chose the four-site OPC water model \cite{2014-OPC}, which is the most recent among those considered.

To weaken the interactions between charged particles in water without altering the ion solvation free energy, one can discard the LB combining rules. This approach is implemented in the NBFIX correction \cite{2018-CUFIX-review}. Specifically, for a given ion pair, this modification selects a Lennard-Jones $\sigma$ parameter that reproduces the experimental osmotic pressure of the solution. In MD, the osmotic pressure is calculated directly using a non-standard simulation box with semipermeable membranes \cite{2010-NBFIX-original}. This procedure yielded the JC+NBFIX+TIP3P force field.

\begin{figure}
\begin{center}
\includegraphics[width=0.8\linewidth]{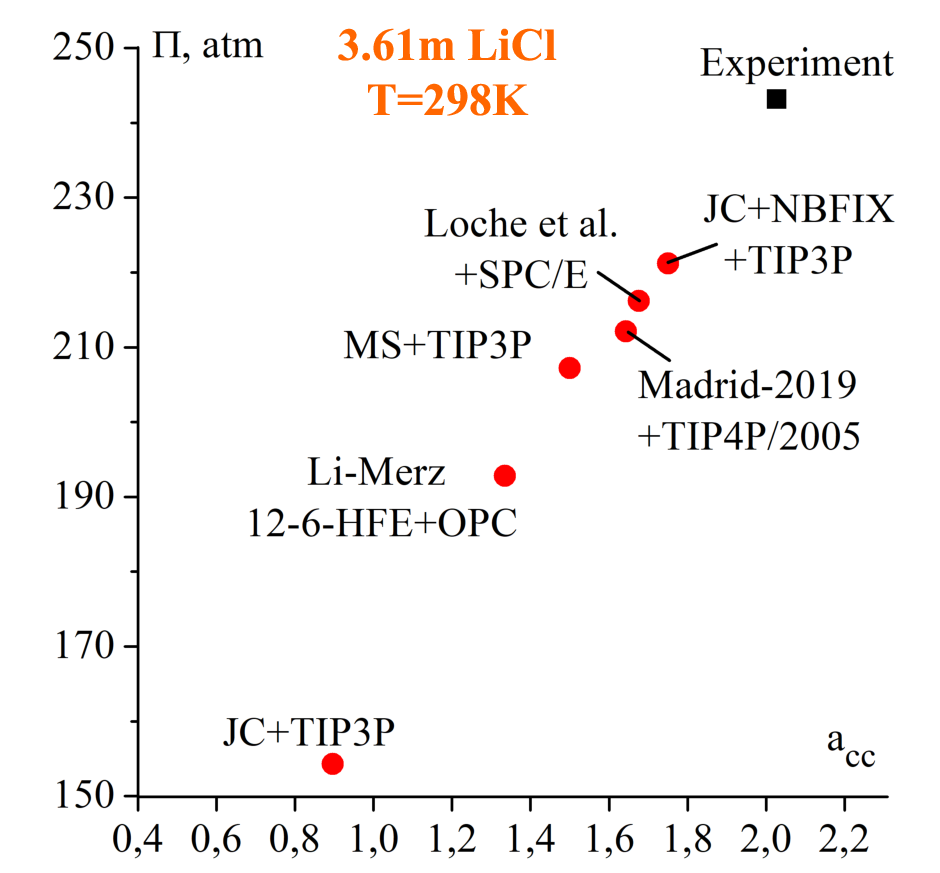}
\caption{\small Correlation between the osmotic pressure of an aqueous LiCl solution, $\Pi$, and the activity derivative, $a_{cc}$, at a molality of 3.61~mol/kg and $T=298$~K. The force fields are listed in Table~\ref{table-ff}. With the Li-Merz 12-6-4+OPC force field, the salt crystallized.
\label{fig-acc-Pi}
}
\end{center}
\end{figure}

When parameterizing an ion force field, the derivative of ion activity with respect to salt concentration, activity derivative $a_{cc}$, is often included in the target function instead of osmotic pressure (see Table~\ref{table-ff}). Ion activity (the integral of $a_{cc}$) determines osmotic pressure. The value of $a_{cc}$ can be calculated from Kirkwood-Buff solution theory \cite{1951-Kirkwood-Buff} using all pairwise radial distribution functions (RDFs) between the molecules in the system.
These calculations are typically performed in the $NpT$ ensemble, which is not assumed in the original theory. Moreover, obtaining a reliable estimate requires specialized methods for correcting RDFs and summing Kirkwood-Buff integrals \cite{2018-milzetti-KB-acc}. Therefore, taking LiCl as an example, we examined the correlation between $a_{cc}$ and osmotic pressure. We estimated $a_{cc}$ following the optimal method selected in \cite{2018-milzetti-KB-acc}. We simulated a 3.61~m LiCl solution (1014 LiCl pairs and 15601 water molecules) with all considered force fields. The results are presented in Figure~\ref{fig-acc-Pi}.
We indeed observe a nearly linear correlation between $a_{cc}$ and osmotic pressure for the considered force fields. Thus, the two methods for evaluating how accurately a force field reproduces ion-ion interactions, based on $a_{cc}$ and osmotic pressure, are interchangeable. However, it should be noted that estimates based on the osmotic pressure prove to be more reliable. For the JC+NBFIX+TIP3P force field, the standard error of the mean (SEM) calculated over twenty 5~ns blocks was 1.1~atm for the osmotic pressure with a mean value of 221.2~atm, whereas for $a_{cc}$ it was 0.035 with a mean value of 1.763 (note that the expression for $a_{cc}$ includes an additive constant of 1, so it is more appropriate to compare the error against $a_{cc}-1=0.763$). It should be noted that these conclusions apply only to LiCl at a concentration of 3.61~m. In other cases, the picture may change.

\begin{figure}
\begin{center}
\includegraphics[width=0.8\linewidth]{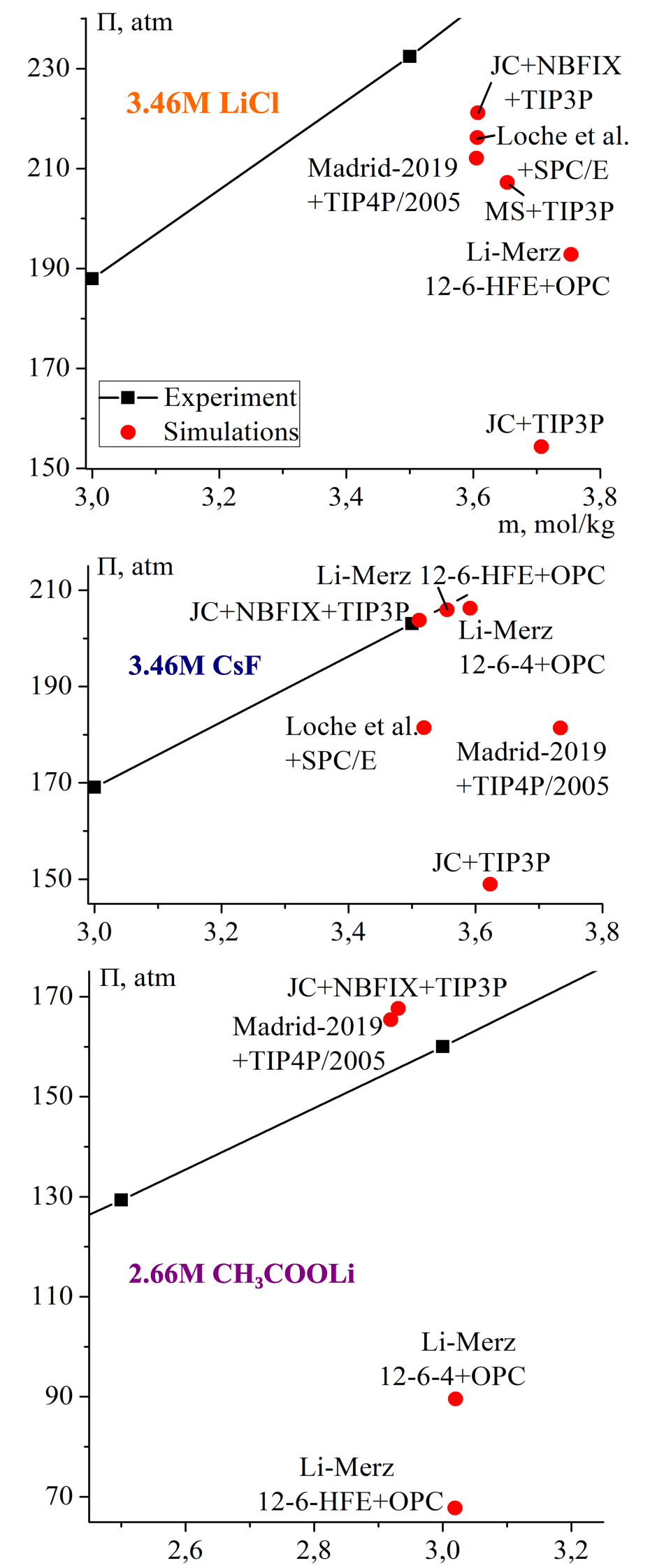}
\caption{\small Osmotic pressure, $\Pi$, and molality, $m$, of aqueous solutions of three salts (LiCl, CsF, and lithium acetate) obtained with different force fields (data from Table~\ref{table-osmotic-pressure}). Experimental data \cite{1972-Hamer-OsPress} are shown for comparison. $T=298$~K.
\label{fig-osm-pressure}
}
\end{center}
\end{figure}

The osmotic pressure values calculated with different force fields at moderate molar concentrations of three salts are summarized in Table~\ref{table-osmotic-pressure} and shown in Figure~\ref{fig-osm-pressure}.
\begin{table}
\fontsize{10pt}{10pt}\selectfont
\caption{\small Osmotic pressure (in atm) of selected aqueous salt solutions calculated with different force fields. The molar concentration is 2.66~M for lithium acetate and 3.46~M for LiCl and CsF. The molality (in mol/kg) is given in parentheses. Data were computed following the procedure from \cite{2012-parametrization-DNA-ions}. After $\pm$, we report standard errors of the mean (SEM) evaluated by block averaging. The results are visualized in Figure~\ref{fig-osm-pressure}.
\label{table-osmotic-pressure}
}
\begin{tabular}{|lccc|}
\hline 
\multicolumn{4}{|l|}{}\\[-6pt] 
Force           & Lithium & LiCl & CsF \\
field                & acetate  &          &        \\
\hline
\multicolumn{4}{|l|}{}\\[-6pt] 
MS+TIP3P                    & crystal\footnotemark[1]  & 207.2$\pm$1.3              &   \\
                                      &                                        & (3.65$\pm$0.01)           &   \\
\multicolumn{4}{|l|}{}\\[-6pt] 
JC +TIP3P                     & crystal\footnotemark[1]  & 154.3$\pm$1.3              & 148.9$\pm$1.2 \\
                                      &                                        & (3.71$\pm$0.01)           & (3.62$\pm$0.01) \\
\multicolumn{4}{|l|}{}\\[-6pt]                       
JC+NBFIX                  &   167.6$\pm$1.5            & 221.2$\pm$1.1               & 203.8$\pm$1.1   \\
+TIP3P                        &    (2.93$\pm$0.01)         & (3.61$\pm$0.01)           & (3.51$\pm$0.01)\\
\multicolumn{4}{|l|}{}\\[-6pt]                        
Loche et al.                  &  crystal\footnotemark[1]& 216.2$\pm$1.5              & 181.4$\pm$1.2  \\
+SPC/E                        &                                        & (3.61$\pm$0.01)           & (3.51$\pm$0.01) \\
\multicolumn{4}{|l|}{}\\[-6pt]                       
Li-Merz                     &  89.5$\pm$1.5                & crystal\footnotemark& 206.2$\pm$1.8 \\
12-6-4+OPC              &  (3.02$\pm$0.02)           &                                        & (3.59$\pm$0.01)\\ 
\multicolumn{4}{|l|}{}\\[-6pt]       
Li-Merz                   &  67.7$\pm$1.3                 & 192.8$\pm$1.6       & 206.0$\pm$1.6          \\
12-6-HFE                 &  (3.04$\pm$0.03)             & (3.75$\pm$0.01)    & (3.55$\pm$0.01)    \\
+OPC                       &                                           &                                        & \\ 
\multicolumn{4}{|l|}{}\\[-6pt]  
Madrid-2019              & 165.4$\pm$2.8       & 212.1$\pm$1.8       & 181.4$\pm$1.4            \\
+TIP4P/2005             & (2.92$\pm$0.01)     & (3.60$\pm$0.01)     & (3.73$\pm$0.01)          \\
\multicolumn{4}{|l|}{}\\[-6pt]                                                        
\hline
\multicolumn{4}{|l|}{}\\[-6pt]  
Exp. \cite{1972-Hamer-OsPress}          & 129.3 (2.5)         & 232.4 (3.5)         & 203.1 (3.5)        \\
                                   & 160.0 (3.0)         & 281.2 (4.0)         &                           \\
\hline
\end{tabular}
\footnotetext[1]{The salt crystallized.}
%\footnotetext[2]{We obtained a value lower than the estimate of $\sim$237~atm reported in \cite{2012-parametrization-DNA-ions}.}
\end{table}              
\subsection{LiCl}
\label{subsection-Results-LiCl}
\noindent
None of the considered force fields succeeded in reproducing the experimental osmotic pressure (see Figure~\ref{fig-osm-pressure}): the interionic interactions are overly strong in all of them. Moreover, with the Li-Merz 12-6-4+OPC force field \cite{2021-Li-Merz-ions} the LiCl salt crystallized. The cause of such a large discrepancy with this force field appears to be an incorrect choice of one target parameter value for the lithium ion. For lithium, direct experimental determination of the ion-oxygen distance (IOD) and the coordination number (CN), i.e., the number of water molecules in the first coordination sphere, is technically challenging. Unfortunately, many authors (including the developers of the Li-Merz 12-6-4 force field \cite{2021-Li-Merz-ions}, as well as others \cite{2021-LJ-for-osmotic-pressure,2026-RISM-ions-Case}) rely on experimental data compiled in Marcus's 1988 review \cite{1988-Marcus-review-Li-5}, which reports an IOD greater than 2~\AA{}, even though in 2009 Marcus incorporated data from post-1993 experiments showing an IOD smaller than 2~\AA{} \cite{2009-Marcus-review-Li-4}. This difference seems minor, but the IOD determines the CN. In complexes of the lithium ion with various ligands, CNs of both 4 and 6 occur (with corresponding IODs of $\sim$1.95~\AA{} and 2.11~\AA{}), but indirect evidence indicates that the CN of the lithium ion in aqueous solution is 4 \cite{2012-Alcali-metals-hydration-exp,2022-Persson-hydrated-ions}. In the Li-Merz 12-6-4 and 12-6-IOD parameter sets \cite{2021-Li-Merz-ions}, the CN is equal to 5 (as well as in the force fields from \cite{2021-LJ-for-osmotic-pressure}). The Li-Merz 12-6-HFE parameter set from \cite{2021-Li-Merz-ions} exhibits the correct $\text{CN}=4$, and crystallization of LiCl at 3.5~M does not occur, although the osmotic pressure of the solution remains significantly underestimated. Notably, with all other considered force fields, the CN of the lithium ion is 4.

\begin{figure}
\begin{center}
\includegraphics[width=0.85\linewidth]{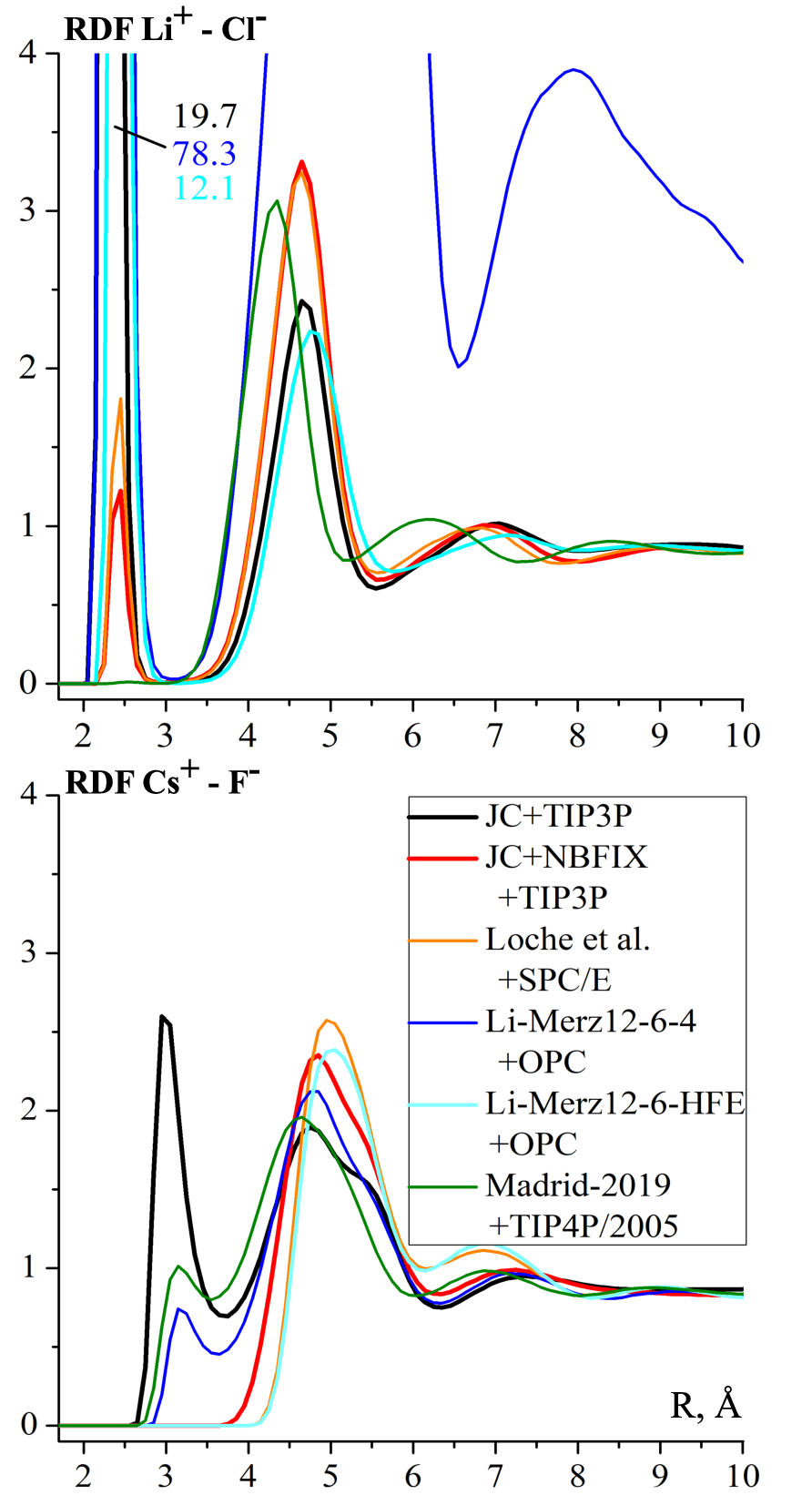}
\caption{\small 
Radial distribution functions (RDFs) for Li$^+$-Cl$^-$ and Cs$^+$-F$^-$ ion pairs within different force fields in the systems for which we obtained the osmotic pressure values reported in Table~\ref{table-osmotic-pressure} (molality of 3.5-3.8~mol/kg). The RDFs were normalized to the volume of the salt subcell of $60\times60\times40$~\AA$^3$ (see the MD simulation setup for osmotic pressure determination in Section~\ref{section-Methods}).
\label{fig-RDFs}
}
\end{center}
\end{figure}

The developers of the JC+NBFIX+TIP3P force field point out that experimental osmotic pressure values could not be reproduced for LiCl, because further changing the $\sigma$ parameter does not increase the pressure \cite{2012-parametrization-DNA-ions}. The Loche et al.+SPC/E force field yields results very similar to those of JC+NBFIX+TIP3P, and the Li$^+$-Cl$^-$ RDFs for these models also nearly coincide (see Table~\ref{table-osmotic-pressure} and Figure~\ref{fig-RDFs}).
This similarity is expected since the developers of the Loche et al. force field included $a_{cc}$ in their target function, which, as we have seen (see Fig.~\ref{fig-acc-Pi}), correlates with osmotic pressure \cite{1972-Hamer-OsPress}.

Unlike in the other force fields, in the Madrid-2019+TIP4P/2005 force field Li$^+$ and Cl$^-$ ions do not form direct contacts up to the saturation concentration (see, e.g., \cite{2024-MD-LiCl-in-water}). Experimental determination of the number of direct contacts between monatomic ions is challenging, and experimental studies provide evidence for both a large number and a complete absence of contacts between Li$^+$ and Cl$^-$ ions (see, e.g., \cite{2012-Neutron-X-ray-contacts-Li-Cl,2024-Li-Cl-contacts-in-solution} and references therein), although more recent data indicate the presence of direct contacts even in dilute solutions. Quantum-chemical calculations likewise yield conflicting estimates \cite{2008-LiCl-solution-ab-initio-MD,2026-TD-ions-pairs-LiCl-formation-membranes}. Therefore, the absence of direct Li$^+$-Cl$^-$ contacts in the Madrid-2019+TIP4P/2005 force field cannot be unambiguously considered a flaw of this force field.

Nevertheless, even in the complete absence of direct Li$^+$-Cl$^-$ contacts, the Madrid-2019+TIP4P/2005 force field still underestimates the osmotic pressure of the solution (see Table~\ref{table-osmotic-pressure}). Thus, the formation of an outer-sphere (solvent-mediated) contact remains excessively favorable even after the 0.85 charge scaling applied in this force field. Comparing the Li$^+$-Cl$^-$ RDF of this force field with those of the other force fields reveals that all water-mediated contacts in it occur at shorter distances (see Figure~\ref{fig-RDFs} and \cite{2018-Li-Cl-29-force-fields}), indicating that the issue here is not merely the number of contacts. Adjusting the osmotic pressure requires modifying the ion-water interactions.
\subsection{CsF}
\label{subsection-Results-CsF}
\noindent
We derived the NBFIX correction for Cs$^+$-F$^-$ pair in the JC+NBFIX+TIP3P force field following the procedure from \cite{2012-parametrization-DNA-ions}. In doing so, we had to eliminate all direct contacts between Cs$^+$ and F$^-$, yet this was still insufficient to reach the experimental value \cite{1972-Hamer-OsPress} of the osmotic pressure. A further increase in $\sigma$ was required to repel ions forming outer-sphere contacts. The same problem may have occurred in the derivation of the NBFIX correction for LiCl in \cite{2012-parametrization-DNA-ions}, where the authors did not achieve the increase in osmotic pressure upon increasing $\sigma$. Increasing $\sigma$ beyond the direct-contact distance disrupts proper geometry of ion-water contacts.

Among the other force fields, the best results for the osmotic pressure of CsF solution were obtained with both Li-Merz force fields \cite{2021-Li-Merz-ions}. Although their values of osmotic pressure differ only slightly (see Table~\ref{table-osmotic-pressure} and Figure~\ref{fig-osm-pressure}), these force fields yield different results at the level of local structure: the Li-Merz 12-6-4+OPC force field allows formation of direct contacts between ions, and the peaks for water-mediated contacts are shifted to shorter distances and have significantly lower magnitude (see Figure~\ref{fig-RDFs}).

As in the case of LiCl, available experimental data do not allow an unambiguous conclusion regarding the presence or absence of direct contacts between Cs$^+$ and F$^-$ ions at moderate concentrations. For example, reverse Monte Carlo modeling based on diffraction data \cite{2012-mile-CsF-sol-exp-struct} indicated the presence of direct contacts at concentrations much higher (7.66~M) than those studied here (3.46~M). Conversely, conductivity \cite{1977-pethybridge-CsF-cond} and potentiometric \cite{1984-chan-CsF-pot} measurements detected no direct contacts at much lower ($\leq$1~M) concentrations. Therefore, the absence of direct contacts with the Li-Merz 12-6-HFE+OPC force field cannot currently be considered a force field artifact.

It can be argued that the Li-Merz 12-6-4+OPC force field should provide a more realistic description, as the solution density in this force field is closer to experimental data than in the Li-Merz 12-6-HFE+OPC force field. Indeed, the primary advantage of the Madrid-2019+TIP4P/2005 force field is its accurate reproduction of experimental solution densities \cite{2022-chaotropes-in-Madrid}, against which the molalities obtained in the cell with semipermeable walls in Table~\ref{table-osmotic-pressure} can be compared (see also Figure~\ref{fig-osm-pressure}).

In \cite{2024-Duenas-Herrera-MonovIon} (the Loche et al.+SPC/E potential), the authors applied an NBFIX-like approach of individually tuning pairwise Cs$^+$-F$^-$ interactions, but, compared to JC+NBFIX+TIP3P, used a different water model, SPC/E. Although the resulting model still somewhat underestimates the osmotic pressure, direct contacts between ions are likewise absent in the system, and the equilibrium distance of the outer-sphere contact is even larger than in the JC+NBFIX+TIP3P model. Thus, the number of outer-sphere contacts expectedly depends on the choice of water model, even without increasing its complexity or altering the functional form of the ion-ion potentials. We see that for CsF, improving the water model in combination with NBFIX is insufficient to simultaneously reproduce the osmotic pressure and the local structure of the solution (and, consequently, the system density).

The Madrid-2019+TIP4P/2005 force field underestimates the osmotic pressure of CsF solutions. However, the NBFIX correction cannot be applied in this case, because pairwise Cs$^+$-F$^-$ interactions are already explicitly defined within this force field to reproduce experimental densities.
\subsection{Lithium Acetate and Lithium Dimethyl Phosphate}
\label{subsection-Results-acetate-DMP}
\noindent
When applying the LB rules to derive the interaction potential between Li$^+$ ions and acetate oxygen atoms, we obtained an adequate osmotic pressure for lithium acetate only with the Madrid-2019+TIP4P/2005 force field. With the Li-Merz 12-6-4+OPC and Li-Merz 12-6-HFE+OPC force fields, the osmotic pressure proved severely underestimated, whereas with the MS+TIP3P, JC+TIP3P, and Loche et al.+SPC/E force fields, the salt crystallized.

The result of Loche et al.+SPC/E is particularly surprising because its developers \cite{2024-Duenas-Herrera-MonovIon,2021-Loche-TrsFF} parameterized multiple ions simultaneously while largely retaining the LB combining rules for pairwise interactions. This enabled them to improve the transferability of the force field when applying these rules. They demonstrated \cite{2021-Loche-TrsFF} that a single parameter set derived in this way can be used with several water models. However, our results show that even this approach fails to improve performance when the LB rules are applied to define interactions with ions parameterized within a different force field development strategy.

In the JC+NBFIX+TIP3P force field \cite{2012-parametrization-DNA-ions}, the NBFIX correction was also derived for the cation-oxygen pair in acetate salts. In our calculations, the osmotic pressure proved even slightly overestimated, which is most likely due to a different set of partial charges used for the acetate molecule. The authors of \cite{2012-parametrization-DNA-ions} demonstrated that the same parameter set also performs adequately for dimethyl phosphate (DMP) salts within the limited range of experimental data available for these salts (owing to the scarcity of data for DMP, acetate was chosen as a model system for DNA phosphate in the first place).

With both the Madrid-2019+TIP4P/2005 and JC+NBFIX+TIP3P force fields, very few direct contacts occur between the ions. Unlike for monatomic salts, for DMP salts experimental data are available. Raman spectroscopy shows that, in an aqueous solution of 0.2~M DMP with 3~M LiCl, 27\% of the DMP ions are in direct contact with Li$^+$ ions \cite{2011-christian-DMP-Ion-Raman}.
The 1D spectroscopy estimates are supported by 2D IR spectroscopy and quantum-chemical calculations \cite{2019-schauss-DMP-2D-IR-AbIni}, at least when strong direct contacts (strongly shifting the frequency) form, as in the case of lithium and magnesium.

We simulated a DMP solution with LiCl salt at the experimental composition \cite{2011-christian-DMP-Ion-Raman}. 
Partial charges and Lennard-Jones interaction parameters for DMP were adopted from the DNA model, as in \cite{2025-Puyo-Fourtine-DNA-ECC-OL15}. The results are summarized in Table~\ref{table-DMP-contacts}.
\begin{table*}
\fontsize{10pt}{10pt}\selectfont
\caption{\small Fraction of DMP molecules in contact with Li$^+$ ions in an aqueous LiCl solution: comparison of simulations with different force fields against experimental data \cite{2011-christian-DMP-Ion-Raman}. The concentrations are 0.2~M DMP and 3~M LiCl.
\label{table-DMP-contacts}
}
\begin{tabular}{|lcccc|}
\hline 
\multicolumn{5}{|l|}{}\\[-6pt] 
                       & Cation in the & Cation in the     & Cation in both                       & Any number of cations  \\
                       & 1st CS, \%   &  2nd CS, \%  & the 1st and 2nd CS, \%        & in the 1st or 2nd CS, \%  \\                       
\hline
\multicolumn{5}{|l|}{}\\[-6pt] 
MS +TIP3P     & 99.8                & 0.2            & 99.1                             & 100    \\
 \multicolumn{5}{|l|}{}\\[-6pt] 
JC +TIP3P      & 91.0              & 8.6             & 86.7                            & 99.7    \\
\multicolumn{5}{|l|}{}\\[-6pt]                       
JC+NBFIX +TIP3P & 1.8                & 86.6           & 1.3                              & 88.4   \\
\multicolumn{5}{|l|}{}\\[-6pt]                        
Madrid-2019           & 2.1           & 85.4        & 1.5       & 87.5   \\
+TIP4P/2005           &      &   &  &    \\
\multicolumn{5}{|l|}{}\\[-8pt]   
\hline                   
\multicolumn{5}{|l|}{}\\[-6pt]   
Experiment              & 26.8             & 6.5                          &                                  & 33.3   \\
\hline                                              
\end{tabular}
\end{table*}
We obtained that with the MS+TIP3P and JC+TIP3P force fields without the NBFIX correction, a nonbridging oxygen atom of nearly every DMP molecule is in direct contact with a lithium ion, whereas with JC+NBFIX+TIP3P and Madrid-2019+TIP4P/2005, such direct contacts occur, on the contrary, far too rarely.

Notably, the authors of \cite{2011-christian-DMP-Ion-Raman} also estimated the fraction of DMP molecules forming exclusively outer-sphere contacts with ions. The result was that only 20\% of the total number of DMP molecules in contact with lithium ions form outer-sphere contacts. This fraction appears overly small, as it implies that the total fraction of DMP molecules contacting lithium ions either directly or via a single water molecule is only 33\%. It is possible that outer-sphere contacts between ions and DMP exert a weaker effect on the spectrum than the authors of \cite{2011-christian-DMP-Ion-Raman} assumed.

According to our simulations of this system with the JC+NBFIX+TIP3P force field, the first two coordination spheres of two non-bridging oxygen atoms of a DMP molecule contain an average of 19 solvent particles (water molecules or ions). Meanwhile, in an aqueous solution of 0.2~M DMP with 3~M LiCl, there are approximately 16 water molecules per lithium ion. From a purely statistical standpoint, even without accounting for electrostatic attraction, the probability of finding a lithium ion in contact with DMP should exceed 50\%. In our simulations, the fraction of DMP molecules in contact (either direct or outer-sphere) with a Li$^+$ ion was 88\% with the JC+NBFIX+TIP3P force field and 100\% with the JC+TIP3P and MS+TIP3P force fields. If the experimental estimates \cite{2011-christian-DMP-Ion-Raman} are accurate, the force fields in the system would need to be modified so as to nearly eliminate outer-sphere contacts between Li$^+$ and DMP while preserving an appreciable number of direct contacts.

The issue of overly strong ion-water interactions in classical MD, which we encountered when simulating LiCl and CsF solutions, is a well-documented challenge primarily affecting large ions \cite{2012-water-diff-in-salts-solutions-chaotropes-problem,2020-wrong-rotation-around-ions}. Ion charge scaling fails to resolve this problem, especially at high salt concentrations \cite{2022-chaotropes-in-Madrid}. However, qualitatively accurate results remain achievable if the studied phenomena are governed by biomolecule-ion interactions rather than solvent effects. The transition to non-canonical A- and C-DNA conformations in concentrated salt solutions exemplifies this regime, being driven by ions near the DNA surface.
\subsection{Comparison of Solvent Force Fields and DNA Simulations}
\label{subsection-Results-DNA}
\noindent
The best performance in reproducing the properties of salt solutions was demonstrated by the Madrid-2019+TIP4P/2005 force field. Although the hydration free energy is artificially underestimated when scaled charges are used, structural characteristics of the system, such as the density and the first peak of the ion-water RDF, agree well with experimental data. This force field also yielded reasonable osmotic pressure values, not only for the salts included in the parameterization set, but also for lithium acetate when applying the standard LB combining rules. This suggests that the force field can accurately describe ion interactions with other polar atoms of DNA, for which LB rules must be applied due to the lack of experimental data.

Force fields with full ion charges combined with older three-site water models can reproduce experimental values of osmotic pressure when using NBFIX corrections, but this comes at the expense of distorting the local solution structure. Specifically, in a lithium dimethyl phosphate solution, virtually no direct contacts remain, which contradicts experimental findings. With the NBFIX correction, the density of a CsF solution also proved overestimated compared to experiment. In this case, the NBFIX correction directly alters outer-sphere contacts, disrupting the local water structure around ions.

Employing a more modern four-site water model compared to older water models generally improves force field performance when applying the LB combining rules. Lithium acetate salt does not crystallize with the Li-Merz 12-6-HFE+OPC force field, although osmotic pressure remains severely underestimated. Moreover, this model reproduces osmotic pressure for the CsF solution, albeit at the expense of an error in density, similar to three-site water models with NBFIX. Refining the functional form of the pairwise potentials in the Li-Merz 12-6-4+OPC force field also yields further improvement for the CsF solution. The inaccurate CN of the Li$^+$ ion with this force field prevented us from assessing the effectiveness of this modification for LiCl and lithium DMP. However, with this force field, NaCl (where both ions exhibit the correct CN) crystallizes at a concentration of 3.61~mol/kg, much lower than the NaCl saturation point. Ion-ion potential parameters derived from target functions that do not account for solution properties exhibit very poor transferability to saturated salt solutions \cite{2020-LJ-for-solubility}. The only somewhat acceptable result for NaCl solubility is obtained with the JC ions in SPC/E water; however, the same JC ions yield the usual poor performance in TIP3P water \cite{1987-SPC}.

Because developing a new ion force field was beyond the scope of this work, for DNA simulations we selected the most suitable force field among those examined. On average, the Madrid-2019+TIP4P/2005 force field performed best; however, it requires scaling the DNA charges by 0.85. Currently, such force fields are not yet widely adopted, lack proper verification, or may suffer from already identified flaws. For instance, in the DES-Amber force field \cite{2022-new-Amber-for-complexes}, which scales charges by 0.9, the population of BII phosphate conformations is underestimated, which is critical for the processes studied here. The developers of the Amber+OL family of force fields consider it feasible to scale charges without modifying other interactions in the model \cite{2025-Puyo-Fourtine-DNA-ECC-OL15}. Since this force field family includes 1-4 electrostatic interactions (scaled by a factor of 5/6), altering them via charge scaling can cumulatively affect the stability of non-canonical conformations. Consequently, a more accurate description of the solvent and its interactions with DNA may be offset by changes in the internal potential of DNA itself.
%accounts for Coulomb interactions between the terminal atoms of a torsion angle

Ultimately, we selected the JC+NBFIX+TIP3P force field, in which the potentials of interest in the context of DNA conformational transitions have already been tuned and which has already demonstrated an accurate description of solvent-DNA interactions \cite{2018-CUFIX-review}. With this force field, the number of cation-phosphate contacts is noticeably underestimated (see Table~\ref{table-DMP-contacts}). To examine the opposite limiting case, we also performed simulations with the JC+TIP3P force field, in which, conversely, a large number of direct contacts forms between phosphates and cations. The JC+TIP3P force field differs minimally from JC+NBFIX+TIP3P, allowing us to directly evaluate the effect of the solvent.
\section{DNA Duplex in Concentrated Salt Solution: Effect of the NBFIX Correction}
\label{section-DNA}
\noindent
We simulated a 33-mer duplex (5'-GA\-GA\-TG\-CT\-AA\-CC\-CT\-GA\-TC\-GC\-TG\-AT\-TC\-CT\-TG\-GAC-3')$\cdot$\-(5'-GTC\-CA\-A\-G\-GA\-AT\-CA\-GC\-GA\-TC\-AG\-G\-GT\-TA\-GC\-AT\-CTC-3') at several different LiCl concentrations with the two force fields, JC+NBFIX+TIP3P and JC+TIP3P. To compare with the results of \cite{2026-Storm-LiDNA-Tweezers}, the DNA conformation in 0.1~M KCl with the JC+NBFIX+TIP3P force field was chosen as the initial B-form structure. The helical parameters of the equilibrated duplexes are summarized in Table~\ref{table-helices-parameters-MD-33mer}.
\begin{table*}
\fontsize{10pt}{10pt}\selectfont
\caption{\small Helical parameters of the 33-mer duplex (5'-GAGATGCTAACCCTGATCGCTGATTCCTTGGAC-3')$\cdot$(5'-GTCCAAGGAATCAGCGATCAGGGTTAGCATCTC-3') ($T = 300$~K) with the OL24+NBFIX+TIP3P force field at several different salt concentrations. For comparison, we also give the results at a single salt concentration without the NBFIX correction. Standard errors of the mean (SEM) are reported (20 blocks, block length $\geq$5~ns). The ranges of the standard deviations are: \textit{Twist}, 0.6-0.7$^{\circ}$; $Slide$, 0.15-0.16~\AA; $Roll$, 1.0-1.2$^{\circ}$; \% BII, 3.1-4.7; \% Asug (percentage of north sugar pucker conformations), 3.7-6.3; $mGr$ (minor groove width), 0.37-0.50~\AA; P-P (distance between adjacent phosphorus atoms on the same strand), 0.032-0.053~\AA.
\label{table-helices-parameters-MD-33mer}
}
%\resizebox{\textwidth}{!}{%
\begin{tabular}{|lccccrcc|} 
\hline 
Step  & \textit{Twist}, $^{\circ}$& \textit{Slide}, \AA & \textit{Roll}, $^{\circ}$ & \% BII & \% Asug &\textit{mGr}, \AA  & P-P dist., \AA  \\
\hline
\multicolumn{8}{|l|}{}\\[-8pt]
\multicolumn{8}{|l|}{\bf 64 K$^+$ + 33-mer duplex + 0.1M KCl} \\
AA/TT (3)& 34.1$\pm$0.2 & -0.34$\pm$0.02 & -0.1$\pm$0.1  & 20.3$\pm$0.7 & 19.8$\pm$1.6 (A) &              &              \\
AT    (3)& 32.7$\pm$0.1 & -0.77$\pm$0.01 & -0.9$\pm$0.2      &  3.6$\pm$0.6 &  7.3$\pm$0.4 (T) &              &             \\
AG/CT (5)& 32.2$\pm$0.2 & -0.54$\pm$0.03 &  2.8$\pm$0.1  & 19.3$\pm$1.0 & 12.3$\pm$1.0 (G) &              &             \\
AC/GT (1)& 35.3$\pm$0.3 & -0.98$\pm$0.05 & -0.4$\pm$0.5 & 13.2$\pm$2.4 & 24.5$\pm$1.4 (C) &              &             \\
TA    (1)& 33.7$\pm$0.6 &  0.51$\pm$0.06 &  2.1$\pm$0.6      & 39.8$\pm$2.2 &             &              &              \\
TG/CA (4)& 30.0$\pm$0.3 & -0.15$\pm$0.03 &  6.5$\pm$0.3 & 20.9$\pm$0.9 &         &              &                 \\
TC/GA (6)& 39.2$\pm$0.1 & -0.22$\pm$0.03 & -0.3$\pm$0.1 & 31.2$\pm$1.1 &         &              &                  \\
GG/CC (4)& 33.4$\pm$0.2 & -1.14$\pm$0.04 &  5.7$\pm$0.2 & 14.6$\pm$1.0 &         &              &                  \\
GC    (2)& 40.0$\pm$0.3 & -0.46$\pm$0.03 & -1.4$\pm$0.2    & 32.4$\pm$1.4 &             &              &              \\
CG    (1)& 30.1$\pm$0.5 &  0.01$\pm$0.05 &  7.9$\pm$0.4     & 25.1$\pm$1.8 &              &              &             \\
Avg      & 34.3$\pm$0.1 & -0.46$\pm$0.02 &  2.2$\pm$0.1      & 22.0$\pm$0.4 & 15.2$\pm$0.8 & 12.11$\pm$0.08 & 6.791$\pm$0.007 \\
\multicolumn{8}{|l|}{}\\[-8pt]
\multicolumn{8}{|l|}{\bf 64Li$^+$ + 33-mer duplex + 4.4M LiCl} \\
AA/TT (3)& 34.5$\pm$0.2 & -0.01$\pm$0.02 & -0.6$\pm$0.2 & 30.2$\pm$1.6 &  9.0$\pm$1.2 (A) &                &               \\
AT    (3)& 34.2$\pm$0.3 & -0.75$\pm$0.02 & -2.0$\pm$0.3 &  2.8$\pm$0.5 &  2.9$\pm$0.4 (T) &                &               \\
AG/CT (5)& 33.6$\pm$0.2 & -0.28$\pm$0.02 &  0.7$\pm$0.2 & 28.1$\pm$0.9 &  5.3$\pm$0.7 (G) &                &               \\
AC/GT (1)& 36.9$\pm$0.4 & -0.60$\pm$0.04 & -2.1$\pm$0.4 & 18.5$\pm$2.6 & 12.3$\pm$1.3 (C) &                &               \\
TA    (1)& 36.8$\pm$0.4 &  0.83$\pm$0.04 & -1.0$\pm$0.5 & 51.6$\pm$2.3 &                  &                &               \\
TG/CA (4)& 33.2$\pm$0.3 &  0.26$\pm$0.03 &  3.4$\pm$0.3 & 42.3$\pm$1.3 &                  &                &               \\
TC/GA (6)& 39.2$\pm$0.2 &  0.08$\pm$0.02 & -0.8$\pm$0.1 & 37.7$\pm$0.7 &                  &                &               \\
GG/CC (4)& 35.7$\pm$0.1 & -0.71$\pm$0.08 &  3.5$\pm$0.3 & 22.6$\pm$2.3 &                  &                &               \\
GC    (2)& 40.7$\pm$0.3 & -0.35$\pm$0.03 & -2.5$\pm$0.4 & 38.9$\pm$2.7 &                  &                &               \\
CG    (1)& 32.8$\pm$0.4 &  0.31$\pm$0.07 &  5.4$\pm$0.6 & 41.1$\pm$3.0 &                  &                &               \\
Avg      & 35.7$\pm$0.1 & -0.17$\pm$0.02 &  0.5$\pm$0.1 & 31.4$\pm$0.4 &  7.0$\pm$0.5     & 10.95$\pm$0.05 & 6.851$\pm$0.003\\
\multicolumn{8}{|l|}{}\\[-8pt]
\multicolumn{8}{|l|}{\bf 64 Li$^+$ + 33-mer duplex + 7.7M LiCl} \\
AA/TT (3)& 35.1$\pm$0.4 &  0.05$\pm$0.04 & -2.3$\pm$0.4 & 31.9$\pm$1.7 &  9.5$\pm$1.9 (A) &               &               \\
AT    (3)& 34.1$\pm$0.2 & -0.70$\pm$0.01 & -1.7$\pm$0.2 &  2.7$\pm$0.7 &  3.6$\pm$0.4 (T) &               &                \\
AG/CT (5)& 34.2$\pm$0.2 & -0.28$\pm$0.04 &  1.4$\pm$0.2 & 22.4$\pm$1.4 &  6.2$\pm$1.2 (G) &               &               \\
AC/GT (1)& 40.6$\pm$0.7 & -0.56$\pm$0.04 & -3.5$\pm$0.6 &  6.3$\pm$2.4 & 18.2$\pm$1.4 (C) &               &               \\
TA    (1)& 40.2$\pm$0.7 &  1.10$\pm$0.08 & -5.4$\pm$0.9 & 64.8$\pm$4.2 &                  &               &               \\
TG/CA (4)& 32.3$\pm$0.4 &  0.23$\pm$0.04 &  3.8$\pm$0.5 & 36.2$\pm$2.6 &                  &               &               \\
TC/GA (6)& 39.2$\pm$0.2 &  0.12$\pm$0.03 & -1.0$\pm$0.2 & 38.1$\pm$1.7 &                  &               &               \\
GG/CC (4)& 36.2$\pm$0.2 & -0.24$\pm$0.08 &  2.1$\pm$0.3 & 35.9$\pm$1.7 &                  &               &               \\
GC    (2)& 42.4$\pm$0.3 & -0.40$\pm$0.06 & -2.0$\pm$0.3 & 31.6$\pm$3.2 &                  &               &               \\
CG    (1)& 32.9$\pm$0.7 &  0.21$\pm$0.04 &  6.4$\pm$0.6 & 38.9$\pm$3.2 &                  &               &               \\
Avg      & 36.2$\pm$0.1 & -0.09$\pm$0.02 &  0.2$\pm$0.1 & 30.9$\pm$0.6 & 9.2$\pm$0.7      & 10.89$\pm$0.07& 6.850$\pm$0.004\\
\multicolumn{8}{|l|}{}\\[-8pt]
\multicolumn{8}{|l|}{\bf 64 Li$^+$ + 33-mer duplex + 4.4M LiCl - no NBFIX} \\
AA/TT (3)& 29.8$\pm$0.2 & -1.04$\pm$0.04 &  4.2$\pm$0.2 &  1.7$\pm$0.6 & 59.5$\pm$4.7 (A) &               &               \\
AT    (3)& 31.3$\pm$0.2 & -0.88$\pm$0.02 &  2.2$\pm$0.4 &  1.9$\pm$0.8 & 54.3$\pm$2.5 (T) &               &               \\
AG/CT (5)& 30.2$\pm$0.4 & -1.03$\pm$0.03 &  4.6$\pm$0.1 &  6.2$\pm$0.6 & 50.0$\pm$3.1 (G) &               &               \\
AC/GT (1)& 33.2$\pm$0.5 & -1.47$\pm$0.07 &  3.4$\pm$0.3 &  4.6$\pm$2.1 & 66.3$\pm$1.8 (C) &               &               \\
TA    (1)& 30.2$\pm$0.7 & -0.84$\pm$0.11 & 13.1$\pm$1.1 &  5.1$\pm$2.6 &                  &               &               \\
TG/CA (4)& 31.2$\pm$0.3 & -0.66$\pm$0.04 & 11.3$\pm$0.5 & 10.0$\pm$1.1 &                  &               &               \\
TC/GA (6)& 36.6$\pm$0.3 & -0.64$\pm$0.05 &  1.4$\pm$0.4 & 21.1$\pm$2.0 &                  &               &               \\
GG/CC (4)& 31.6$\pm$0.2 & -1.68$\pm$0.03 &  7.9$\pm$0.2 &  2.2$\pm$0.6 &                  &               &               \\
GC    (2)& 39.0$\pm$0.3 & -0.55$\pm$0.05 & -1.6$\pm$0.3 & 34.7$\pm$2.9 &                  &               &               \\
CG    (1)& 33.1$\pm$0.7 & -0.09$\pm$0.07 &  7.5$\pm$0.6 & 23.9$\pm$2.7 &                  &               &               \\
Avg      & 32.7$\pm$0.1 & -0.92$\pm$0.03 &  4.9$\pm$0.2 & 11.1$\pm$0.8 & 57.0$\pm$2.3     & 14.25$\pm$0.10 & 6.459$\pm$0.018\\
\hline 
\end{tabular}
%}
\end{table*}

\begin{figure*}
\begin{center}
\includegraphics[width=0.9\linewidth]{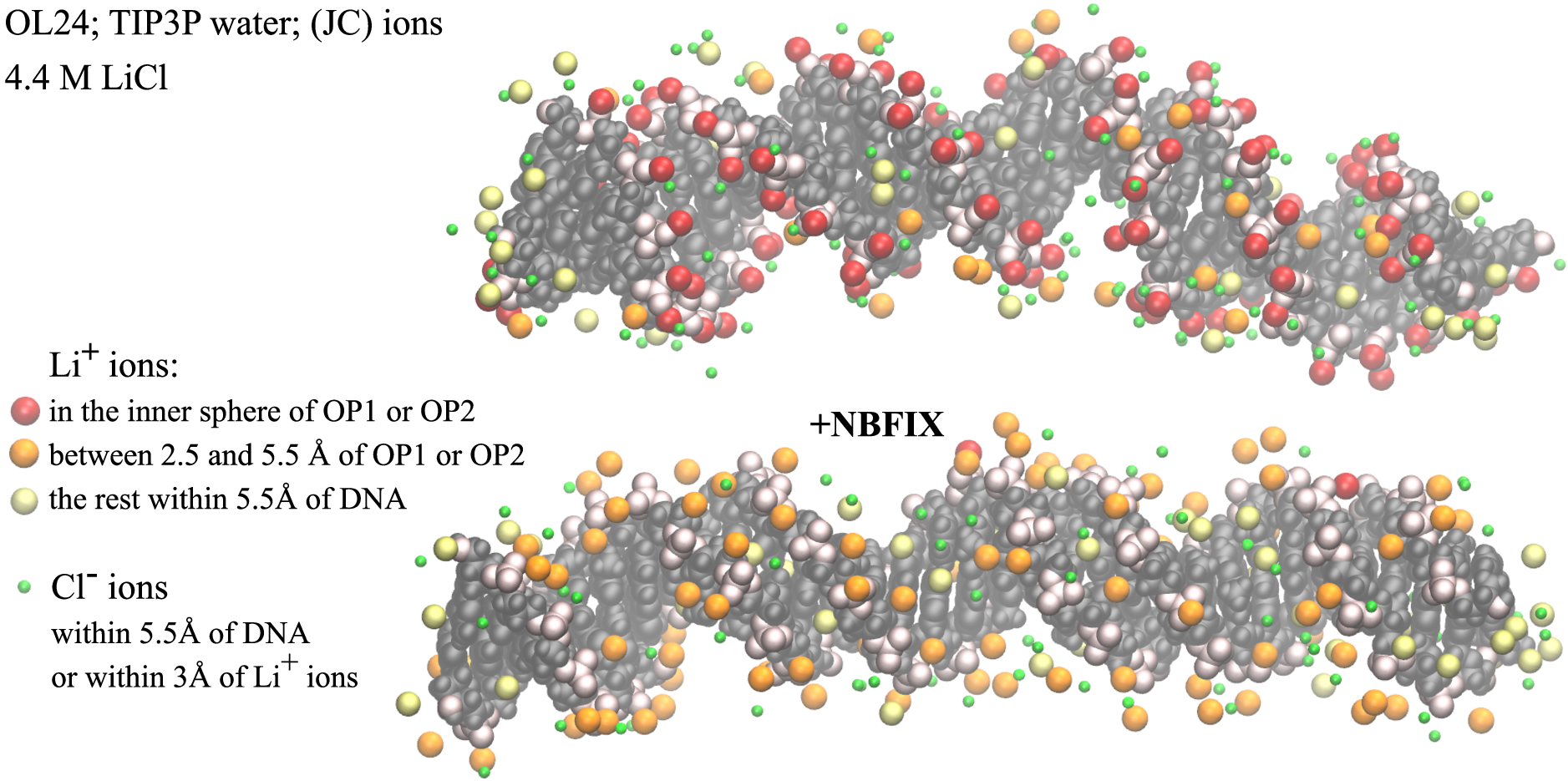}
\caption{\small The 33-mer duplex (5'-GA\-GA\-TG\-CT\-AA\-CC\-CT\-GA\-TC\-GC\-TG\-AT\-TC\-CT\-TG\-GAC-3')$\cdot$\-(5'-GTC\-CA\-A\-G\-GA\-AT\-CA\-GC\-GA\-TC\-AG\-G\-GT\-TA\-GC\-AT\-CTC-3') with the OL24+TIP3P force field and JC ions: variants with and without the NBFIX correction. The LiCl concentration is 4.4~M. All ions within 5.5~\AA{} of the DNA are shown. Phosphate groups on the DNA are highlighted in pink.
\label{fig-DNA-ions}
}
\end{center}
\end{figure*}

As expected, even at a moderate salt concentration of 4.4~M with the JC+TIP3P force field, at least one Li$^+$ ion is present in the first CS of nearly every OP1 and OP2 phosphate oxygen atom (see Figure~\ref{fig-DNA-ions}).
With the JC+NBFIX+TIP3P force field, lithium ions are also located near OP1 and OP2, but in the second CS. With this force field, their total charge likewise exceeds twice the magnitude of the DNA charge, $Q$ (see Table~\ref{table-charges-on-DNA}).
\begin{table*}
\fontsize{10pt}{10pt}\selectfont
\caption{\small Charge of ions (in units of the elementary charge, $e$) located near the 33-mer duplex at 4.4~M LiCl with the force fields without and with the NBFIX correction. Total charge of the 33-mer: $-Q = -64~e$. \textbf{(1) Li$^+$: Dir or Slv} charge of Li$^+$ ions located in the 1st or 2nd CS of any polar atom of DNA \textbf{(2) Cl$^-$: Dir Li$^+$} charge of Cl$^-$ ions in direct contact with the ions from the first column \textbf{(3) Cl$^-$: Dir or Slv} charge of Cl$^-$ ions located in the 1st or 2nd CS of any polar atom of DNA \textbf{(4) Li$^+$: Dir Cl$^-$} charge of Li$^+$ ions in direct contact with the ions from the third column.   
\label{table-charges-on-DNA}
}
\begin{tabular}{|cccccc|}
\hline 
\multicolumn{6}{|l|}{}\\[-6pt] 
                  &(1) Li$^+$: Dir or Slv&(2) Cl$^-$: Dir Li$^+$&(3) Cl$^-$: Dir or Slv&(4) Li$^+$: Dir Cl$^-$& Total-64 \\
\hline
\multicolumn{6}{|l|}{}\\[-6pt] 
JC+TIP3P & 154.4$\pm$5.5       & -51.7$\pm$5.7        & -32.1$\pm$5.0       & 9.5$\pm$3.2           & 16.2$\pm$6.3\\
\multicolumn{6}{|l|}{}\\[-6pt] 
JC+NBFIX & 130.1$\pm$6.6 & -4.6$\pm$2.1 & -60.2$\pm$5.9        & 1.7$\pm$1.3           & 3.0$\pm$7.4 \\
+TIP3P       &                          &                       &                                 &                                &                      \\
\hline
\end{tabular}
\end{table*}
Within the force field without NBFIX, the charge of DNA combined with the charges of the nearest Li$^+$ ions is approximately $1.4Q$, whereas within the force field with NBFIX, it is $\sim Q$. But no ''effective'' charge inversion of the DNA polyion occurs in this process. In such a concentrated salt solution, many Cl$^-$ ions are also present near the DNA and the DNA-bound Li$^+$ ions (see Table~\ref{table-charges-on-DNA}). Consequently, the DNA together with its immediate ionic environment turns out to be only slightly positive: $0.25Q$ and $0.05Q$ within the force fields without and with NBFIX, respectively.

Within the force field with the NBFIX correction, the \textit{Twist} angle increases from 34.7$^{\circ}$ at 0.1~M LiCl to 35.7$^{\circ}$ at 4.4~M LiCl and to 36.2$^{\circ}$ at 7.7~M LiCl, corresponding to $\Delta Tw = 1.0^{\circ}$ and 1.5$^{\circ}$, respectively. The latter value is close to the estimate of 1.6$^{\circ}$ reported in \cite{2024-Mazur-C-DNA} and already exceeds the minimum difference between the crystallographic B and C forms (1.1$^{\circ}$ \cite{1961-Hamilton-C-III}). At the concentration of 7.7~M, over a period of $\sim$10~ns, we observed a metastable state close to the crystallographic C form with $\textit{Twist} = 36.87^{\circ}$ ($Nt = 9.76$; $\Delta Tw = 2.17^{\circ}$; $Roll = -0.66^{\circ}$; $Slide = -0.05$~\AA). The minimum \textit{Twist} angle at which the crystallographic C form has been identified is 37.1$^{\circ}$ ($Nt = 9.7$) \cite{1961-Hamilton-C-III}.

The conformation of the 33-mer duplex within the OL24+JC+TIP3P force field without NBFIX at 4.4~M LiCl proved markedly different from that obtained in simulations with NBFIX. Specifically, the DNA began transitioning toward the A form: the fraction of deoxyribose rings in the C3'-endo pucker (characteristic of the A form) reached 57\%, $Roll$ increased to $\sim$4.9$^{\circ}$, and \textit{Twist} did not increase, but rather decreased by 2.0$^{\circ}$ to 32.7$^{\circ}$.

Schwierz, Lipfert, and co-workers \cite{2026-Storm-LiDNA-Tweezers} modeled the same oligomer using several force fields combined with the MS ions \cite{2018-Mamatkulov-Schwierz}. The authors likewise noted the emergence of a large number of direct contacts between lithium ions and DNA phosphate oxygen atoms. However, in the AMBER-family force fields they employed (OL21 \cite{2021-Amber-for-Z-alpha-gamma} and BSC1 \cite{2016-AMBER-bsc1}), the energy of the C3'-endo deoxyribose conformation is severely overestimated, a flaw that was corrected only in the OL24 force field. Within the OL21 and BSC1 force fields, the ability of a DNA duplex to bend toward the major groove is hindered (because it requires switching sugar puckers to C3'-endo). Therefore the 33-mer duplex in those simulations failed to adopt an A-like conformation, unlike within the OL24+JC+TIP3P force field. Instead, the 33-mer slightly twisted in the opposite direction; the \textit{Twist} angle changed by $\sim$0.8$^{\circ}$. Schwierz, Lipfert, and co-workers also observed a decrease in \textit{Twist} when simulating with the CHARMM36 \cite{2012-CHARMM-for-BII} (an A-philic force field; see \cite{2023-CBA-test-we}) and TUMUC1 \cite{2021-Tumuc1} force fields. They attributed this behavior to flaws in those force fields and/or their combination with the MS ions. However, as we see here, the newest AMBER-family force field, OL24, yields the same result. Once the deoxyribose rings gain the ability to transition into the north pucker, the ions without the NBFIX correction drive the DNA into an A-like form.

\begin{figure}
\begin{center}
\includegraphics[width=0.8\linewidth]{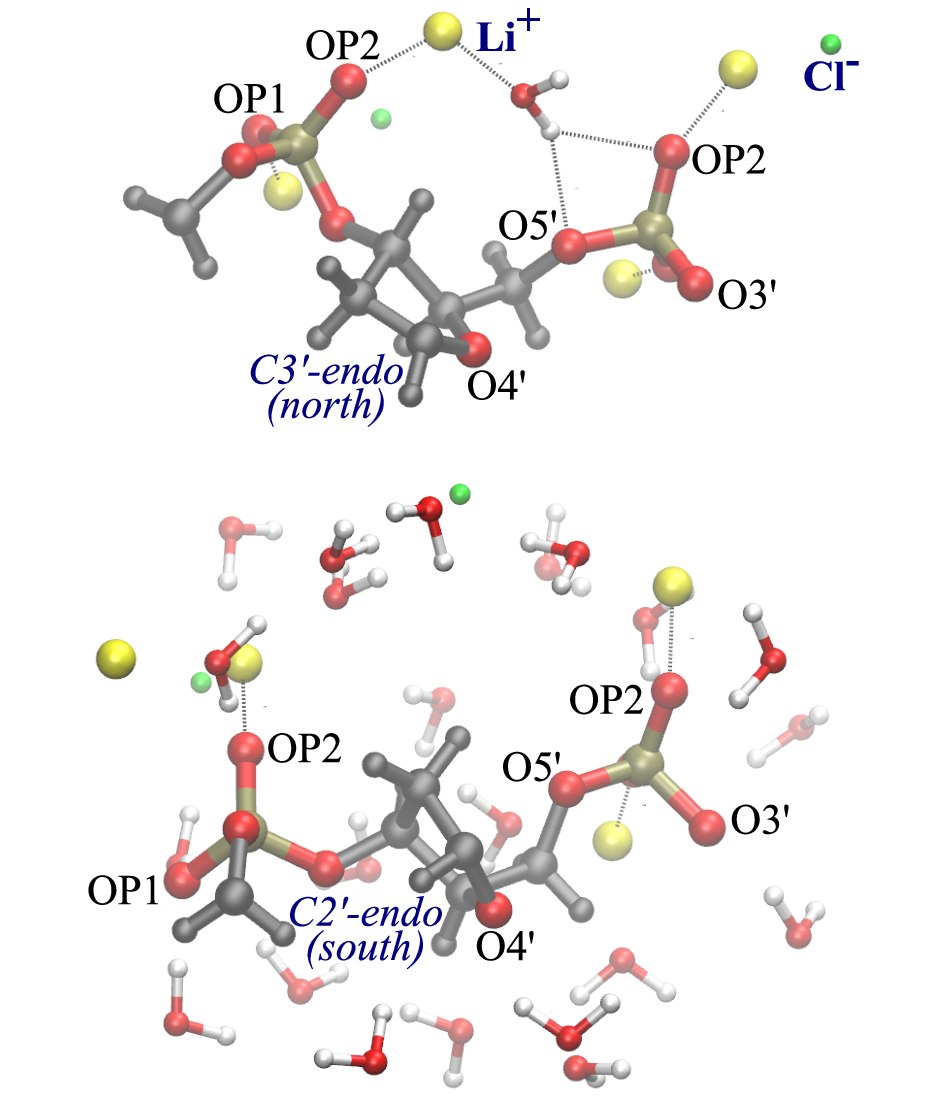}
\caption{\small OL24+JC+TIP3P force field. Coordination of Li$^+$ ions to adjacent phosphates having north (top) and south (bottom) deoxyribose conformations between them. In the latter case, we also show all water molecules near the DNA.
\label{fig-coordination}
}
\end{center}
\end{figure}

The preference for north over south sugar puckers in the presence of ions without the NBFIX correction arises from the highly energetically favorable coordination of Li$^+$ ions to two adjacent phosphates on the same strand (see Figure~\ref{fig-coordination}). When the deoxyribose ring adopts the north conformation, the distance between the phosphates decreases due to displacement of the sugar ring. Consequently, a Li$^+$ ion and a single water molecule can bridge two oxygen atoms of these adjacent phosphates.
The energetic gain from such Li$^+$ ion coordination exceeds the energetic penalty of switching the deoxyribose ring into the north conformation, provided that the energy difference between the south and north conformations agrees with experiment. With an ion in the P-P ionophore, the deoxyribose ring between the bridged phosphates spends 91\% of the time in the C3'-endo conformation, whereas for deoxyribose rings located between phosphates not bridged by an ion, the C3'-endo population is 20\%.

\begin{figure}
\begin{center}
\includegraphics[width=0.8\linewidth]{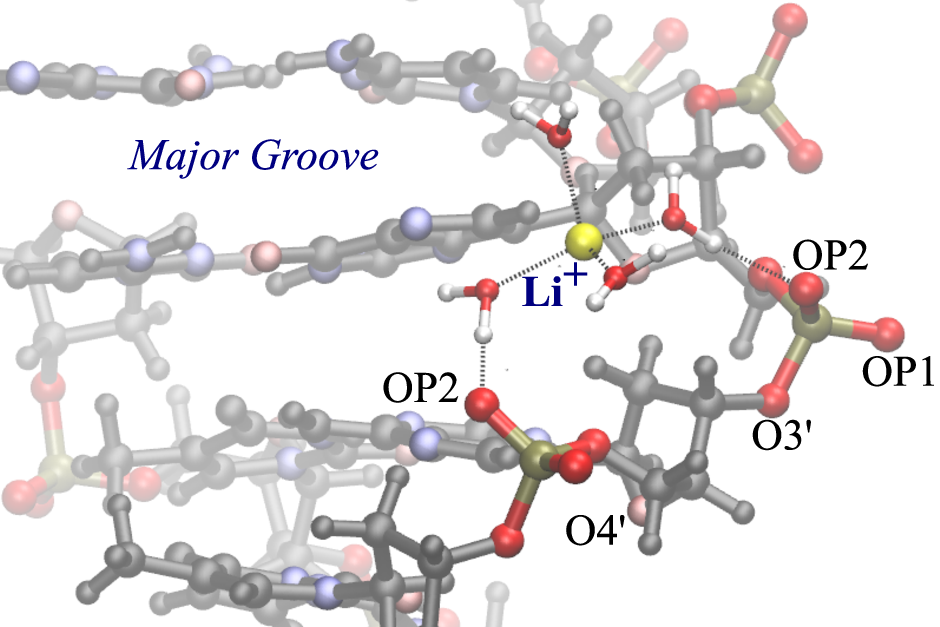}
\caption{\small OL24+JC+NBFIX+TIP3P force field. Coordination of a Li$^+$ ion to adjacent phosphates in the P-P ionophore. The deoxyribose ring is in the south conformation.
\label{fig-coordination-Li}
}
\end{center}
\end{figure}

With the NBFIX-corrected force field, direct contacts between Li$^+$ ions and phosphates become unfavorable owing to the larger $\sigma$ value (in the potential of mean force, the minimum for the outer-sphere contact is deeper than that for the direct contact). 
Cations frequently coordinate to two adjacent phosphates, yet the ions always reside in the second, not the first, CS of the OP1 or OP2 oxygen atoms. A typical binding mode of a Li$^+$ ion in the P-P ionophore is shown in Figure~\ref{fig-coordination-Li}.
Such a binding mode is well compatible with the south deoxyribose conformation. Consequently, as the salt concentration increases, the DNA does not transition into the A-like conformation (accessible with the OL24 force field), but instead adopts the C form.
\section{Mechanism of DNA Twisting in Salt Solution}
\label{section-DNA-Twist}
\begin{figure}
\begin{center}
\includegraphics[width=0.8\linewidth]{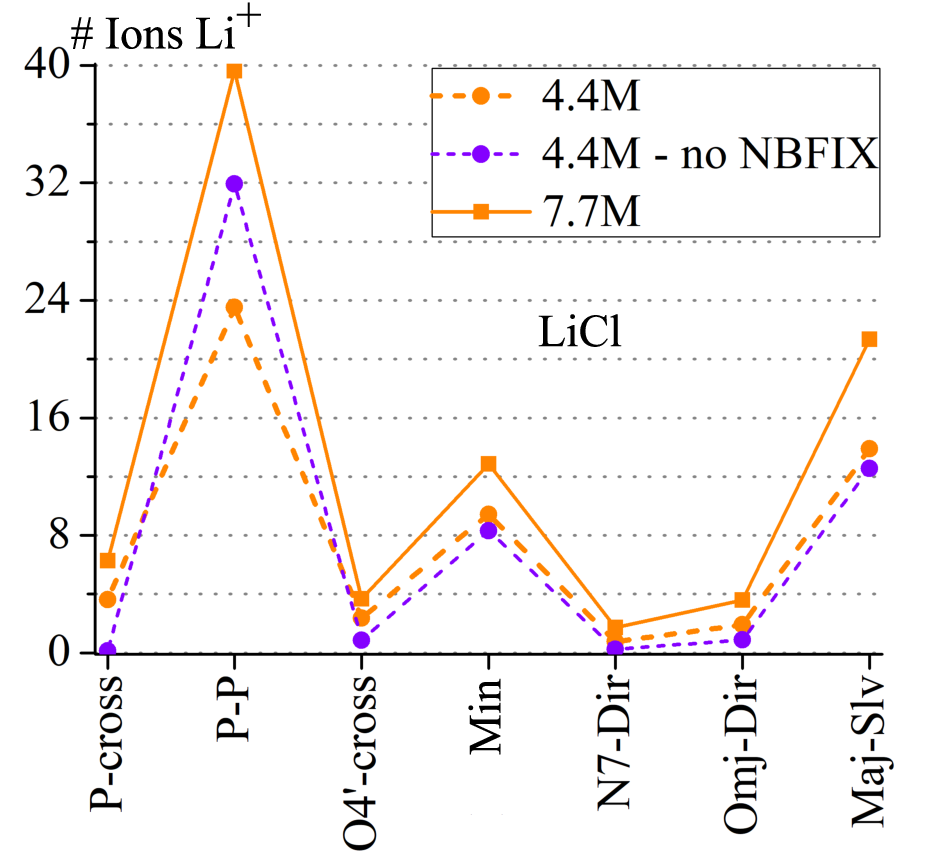}
\caption{\small Comparison of the OL24+JC+TIP3P and OL24+JC+NBFIX+TIP3P force fields: number of ions in different ionophores of the 33-mer duplex. For descriptions of the ionophores, see Table~\ref{table-pockets-description}.
\label{fig-ions-in-pockets}
}
\end{center}
\end{figure}

\noindent
In concentrated salt solutions, DNA overtwisting (or, conversely, untwisting) differs from transitions into non-canonical C and A forms in alcohol solutions. Figure~\ref{fig-ions-in-pockets} shows the distribution of cations among ionophores on the DNA surface (for ion coordination in each specific ionophore, see Table~\ref{table-pockets-description}).
\begin{table*}
\fontsize{10pt}{10pt}\selectfont
\caption{\small Ion coordination by DNA atoms in ionophores (''pockets''). The number following the ionophore name indicates its priority when assigning an ion whose position matches more than one ionophore. Two particles were considered to be in direct contact (first coordination sphere, CS) if the distance between them was shorter than that to the first minimum of their radial distribution function (RDF). Two particles were considered to be in outer-sphere contact (second CS) if both particles were in direct contact with the same water molecule.
\label{table-pockets-description}
}
%\resizebox{\textwidth}{!}{%
\begin{tabular}{|lr||l|}
\hline
\multicolumn{2}{|l||}{}&\\[-8pt]   
Ionophore&&Description   \\
\hline
\multicolumn{2}{|l||}{}&\\[-8pt]             
P-cross  & 1     & two (or more) OP1 or OP2 phosphate oxygen atoms from different DNA strands\\
              &         &  in the 1st or 2nd CS of the ion\\
P-P        & 7      & two (or more) oxygen atoms (OP1, OP2, O3', O5') from different phosphates of the same \\
             &          &strand in the 1st or 2nd CS of the ion \\
\hline                           
\multicolumn{2}{|l||}{}&\\[-8pt]             
O4'-cross& 2    & two O4' atoms from different DNA strands in the 1st or 2nd CS of the ion \\
Min     & 6      & one (or more) polar atom of the minor groove in the 1st or 2nd CS of the ion:\\ 
              &       & (G,A)N3, H21/H22 (hydrogens on (G)N2), (C,T)O2, O4'\\
\hline              
\multicolumn{2}{|l||}{}&\\[-8pt]             
N7-Dir & 3       & one (or more) (G,A)N7 atom of the DNA major groove in the 1st CS of the ion \\
              &        & (no (G)O6 or (T)O4 atoms in the 1st CS)  \\                                      
Omj-Dir & 4     & one (or more) (G)O6 or (T)O4 atom of the DNA major groove in the 1st CS of the ion; \\ 
              &         & direct contacts with (G,A)N7 are possible  \\                          
Maj-Slv & 5 & one (or more) atom of the DNA major groove in the 2nd CS of the ion: \\
              &        &(G,A)N7, (G)O6, (T)O4, H61/H62, H41/H42 (hydrogens on (A)N6 and (C)N4)\\ 
\hline              
\multicolumn{2}{|l||}{}&\\[-8pt]             
P            & 8    & one (or more) oxygen atom (OP1, OP2, O3', O5') of one DNA phosphate in the 1st or 2nd CS \\
        &          & of the ion\\
Bulk & 9 & ion has no inner- or outer-sphere contacts with DNA atoms\\
\hline
\end{tabular}
%}
\end{table*}
The number of ions in the P ionophore is not shown in the figure; because of the high salt concentration in solution, it is very large. In an alcohol solution with a small amount of salt, the O4'-cross ionophore proves to be the most energetically favorable and populated \cite{2025-ionophores-we}. When ions are prevented from occupying this ionophore, DNA transitions into the A form. In a concentrated salt solution, it is energetically more favorable for ions to reside not inside the DNA grooves but outside them, closer to the anions in the solvent. Consequently, the P and P-P ionophores become the most populated; however, the number of ions in them depends linearly on the salt concentration in solution, whereas the increase in the \textit{Twist} angle of the 33-mer duplex slows down.

With the BSC1/OL21+MS+TIP3P force field \cite{2026-Storm-LiDNA-Tweezers}, where Li$^+$ ions can form direct contacts with OP1 and OP2, but the \textit{Twist} angle cannot decrease, both the growth in the number of ions in the P ionophore and DNA twisting slowed down as the salt concentration increased. The saturation of ion binding to phosphates in that model stems from the geometric impossibility of directly coordinating more than three ions to a single phosphate, with the third ion occupying a rather unfavorable position. The reason why the \textit{Twist} angle cannot increase by more than 0.8$^{\circ}$ in that model is more complicated.     

\begin{figure}
\begin{center}
\includegraphics[width=0.8\linewidth]{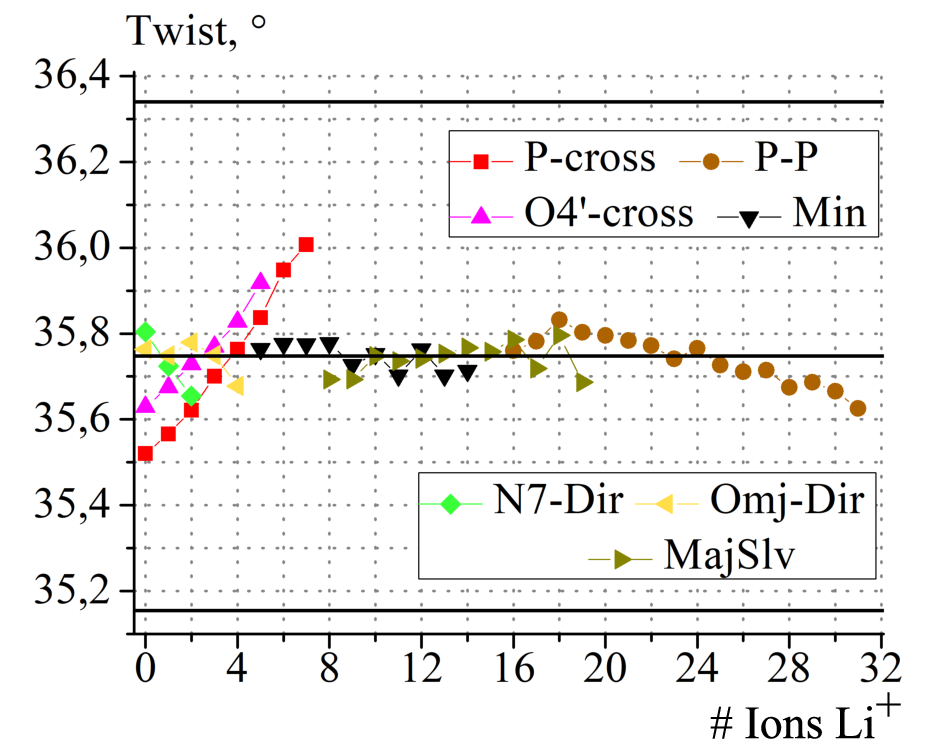}
\caption{\small OL24+JC+NBFIX+TIP3P force field. Correlation between the \textit{Twist} angle of the 33-mer duplex and the number of ions in the ionophores of this duplex (see text). Horizontal lines indicate the mean \textit{Twist} value and its standard deviation $\pm\sigma_{Twist}$ (due to thermal fluctuations).
\label{fig-Twist-ions}
}
\end{center}
\end{figure}

To identify the factors influencing the angle \textit{Twist}, we evaluated (in our model) the correlation between several system parameters and \textit{Twist} at a LiCl concentration of 4.4~M. A 100~ns trajectory was saved every 10~ps. We selected all frames in which a given ionophore contained a specified number of ions and averaged the \textit{Twist} angle over the duplex and across all selected frames. We plotted the resulting mean \textit{Twist} against the number of ions in the given ionophore. To display only relevant and reliable data on the plots, we restricted the variation of the number of ions to $\pm$2 standard deviations from the mean and excluded points obtained from fewer than 20 frames (see Figure~\ref{fig-Twist-ions}). In addition, we performed a linear regression of the duplex-averaged \textit{Twist} against the number of ions in each specific ionophore, as well as against the total charge of the solution near the minor groove (within 15~\AA{} of the helical axis, considering only anions and ions in the Bulk ionophore).

First and foremost, \textit{Twist} showed no correlation with the number of Li$^+$ ions near the phosphate oxygen atoms (in the P ionophore), yielding a Pearson correlation coefficient of $r_{\mathrm{P}} = -3.6 \times 10^{-4}$. With the solution charge near the minor groove of the duplex, the correlation proved small and negative ($r_{\mathrm{P}} = -4.4 \times 10^{-2}$). Plots showing the correlation between the \textit{Twist} of the 33-mer duplex and the number of ions in the remaining ionophores are compiled in Figure~\ref{fig-Twist-ions}.
As one can see, \textit{Twist} positively correlates only with the number of ions in the ionophores P-cross (slope of 0.0771$^{\circ}$, $r_{\mathrm{P}} = 2.298 \times 10^{-1}$) and O4'-cross (slope of 0.05477$^{\circ}$, $r_{\mathrm{P}} = 1.2713 \times 10^{-1}$). The modest values of the Pearson correlation coefficients are due to large thermal fluctuations of the \textit{Twist} angle. Nevertheless, the observed increase in the number of ions in the P-cross and O4'-cross ionophores when increasing the LiCl concentration from 4.4~M to 7.7~M (+2.66 and +1.31, respectively; see Figure~\ref{fig-ions-in-pockets}) corresponds to an increase in \textit{Twist} of $0.205^{\circ} + 0.072^{\circ} = 0.277^{\circ}$, which accounts for 61\% of the observed \textit{Twist} change of 0.454$^{\circ}$.

In the B-philic DNA model with Li$^+$ ions preferring direct contacts with DNA phosphate oxygen atoms OP1 and OP2 (BSC1/OL21+MS+TIP3P) \cite{2026-Storm-LiDNA-Tweezers}, the ions cannot reside in the P-cross ionophores. Indeed, in such a model, coordination of a Li$^+$ ion to DNA phosphates in this ionophore can occur only via a chain OP1-Li$^+$-H$_2$O-OP1. Even at moderate salt concentrations, at least one lithium ion is present in the first CS of any OP1 atom. This ion blocks contacts between the OP1 atom and water molecules - including water molecules from the first CS of any lithium ion (directly) coordinated to an OP1 atom on the opposite strand - thereby preventing the formation of the chain OP1-Li$^+$-H$_2$O-OP1. A chain OP1-Li$^+$-H$_2$O-Li$^+$-OP1 is impossible due to the rigidity of the first CS of lithium. With the MS+TIP3P force field, we did not observe the formation of such chains, nor the bridging of two lithium ions via a chloride ion (Li$^+$-Cl$^-$-Li$^+$) even in an aqueous LiCl salt solution. Chains involving a larger number of water molecules or ions are incompatible with further narrowing of the minor groove and, consequently, with a further increase in the \textit{Twist} angle. Presumably, this is why the authors of \cite{2026-Storm-LiDNA-Tweezers} observed a plateau in the \textit{Twist} angle at moderate LiCl concentrations.
\section{Conclusion}
\label{section-Conclusion} 
\noindent
For simulations of DNA in concentrated aqueous salt solutions, the choice of the solvent force field is critical for analyzing transitions into non-canonical A and C forms. In force fields commonly used in classical molecular dynamics, interactions of charged particles (ions and polar atoms of macromolecules) with water and with one another are severely overestimated. As a result, the ion activity in solution (and the osmotic pressure of the solution) obtained in simulations proves to be much lower than in experiment. Interaction with such a solution may lead to DNA duplex behavior that also deviates from experiment. To address the overestimation of interionic forces in solution, several distinct approaches have been proposed and, accordingly, several different force fields have been developed. We simulated concentrated solutions of LiCl, CsF, lithium acetate, and lithium dimethyl phosphate with seven force fields. We compared with the experimental data, first, the osmotic pressure of aqueous LiCl, CsF, and lithium acetate solutions, and, second, the number of direct contacts between Li+ cations and dimethyl phosphate anions. 

For LiCl, the experimental osmotic pressure could not be achieved with any of the tested force fields; the best results were obtained with those force fields in which there were few or no direct contacts between anions and cations. This failure results from an inaccurate description of ion-water interactions. For CsF, the solution osmotic pressure was reproduced with three force fields, whereas for lithium acetate, it was reproduced with two: Madrid-2019 (based on charge scaling) and Joung-Cheatham (JC) ions with the NBFIX correction (which discards the Lorentz-Berthelot combining rules and includes osmotic pressure in the target function). For these two force fields and two force fields without any correction (MS and JC), we calculated the fraction of dimethyl phosphate anions in direct contact with a Li$^+$ ion. This fraction proved to be close to zero for Madrid-2019 and JC+NBFIX, and close to 100\% for the uncorrected force fields - compared to 27\% in experiment. Thus, none of the examined force fields accurately captures the interaction of Li$^+$ ions with phosphate groups on dimethyl phosphate, and, consequently, on DNA polyion.

We compared the behavior of a DNA duplex (with the OL24 force field allowing the transition into the A form) in a concentrated LiCl solution with JC ions and with JC+NBFIX ions. Experimentally, the DNA helix overtwists at high salt concentrations compared to low-salt solutions. With JC ions, the DNA helix untwisted into an A-like form, and half of the deoxyribose rings switched to the north conformation. In this model, the north conformation becomes favorable owing to the convenient coordination of a Li$^+$ ion to two adjacent phosphates on the same strand. The ion forms a direct contact with one phosphate and an outer-sphere (water-mediated) contact with the other. With JC+NBFIX ions, the \textit{Twist} angle, on the contrary, increased toward a C-like form. When DNA is modeled with a B-philic force field and Li$^+$ ions that favor direct contacts with DNA phosphate oxygen atoms (BSC1/OL21+MS+TIP3P) \cite{2026-Storm-LiDNA-Tweezers}, the duplex overtwists, but to a lesser extent. The reason is that, at high salt, direct contacts of Li$^+$ ions with phosphates block further narrowing of the minor groove via ions in P-cross ionophores or via several water molecules.

Two diametrically opposed views exist regarding the C form of DNA in solution. The first is that, just as in crystals, it represents a DNA conformation different from the B form. C-DNA has a narrower minor groove, a higher fraction of BII phosphate conformations, and a larger \textit{Twist} angle. The second opinion is that it is merely a minor modification of the B form. The latter view was held by Baase and Johnson \cite{1979-CD-nucleosomes-C-form} on the grounds that the increase in \textit{Twist} they measured upon the transition of DNA into the C form was smaller than the difference in this angle between the crystalline C and B forms ($\Delta Tw \sim 0.76-0.77^{\circ}$ versus $1.1-9.5^{\circ}$; see Section~\ref{section-Intro}). Schwierz, Lipfert, and co-workers \cite{2026-Storm-LiDNA-Tweezers} arrive at the same conclusion based on similar arguments ($\Delta Tw \sim 0.8^{\circ}$). The view of Baase and Johnson is understandable because they recorded the CD spectrum starting only at approximately 235~nm (see Figure~6 of \cite{1979-CD-nucleosomes-C-form}). However, Figure~2 of \cite{2026-Storm-LiDNA-Tweezers} clearly reveals an isodichroic point at $\sim$230~nm (see also Figure~4 in \cite{1973-Ivanov-CD-A-B-C}). Its presence demonstrates that the C form is indeed a different DNA conformation. In crystals, the \textit{Twist} angle of this form varies in a very wide range depending on experimental conditions (see Section~\ref{section-Intro}). As can be seen from Table~\ref{table-helices-parameters-MD-33mer}, \textit{Twist} varies from step to step across an equally wide range in both the B and C forms. The C form differs from the B form in that the counterions of the DNA polyion in the C form are localized near the DNA surface, occupying specific ionophores, in the first or second coordination spheres of particular DNA atoms, whereas in the B form they are far away in bulk solution. Forcing counterions out of solution toward the DNA occurs when the DNA is placed in an alcohol solution or a highly concentrated salt solution. The positions of these counterions in ionophores can also be occupied by positively charged protein groups, for example, in nucleosomes. By binding to the DNA, the proteins convert the DNA into the C form, which is detected by CD measurements. The \textit{Twist} angle is not the defining characteristic of the C form of DNA.
 
%isodichroic point            
%
\section{Methods}
\label{section-Methods} 
\noindent
We performed molecular dynamics (MD) simulations of DNA oligomers using the OpenMM package \cite{2017-openmm}. Electrostatic interactions were calculated using the particle-mesh Ewald (PME) method with the error tolerance parameter (\texttt{ewaldErrorTolerance}) of 10$^{-4}$. Non-bonded interactions were truncated at a cutoff distance of 12\AA, with van der Waals interactions smoothly switched to zero between 10 and 12\AA. The temperature was maintained using a Langevin thermostat with a friction coefficient of 1~ps$^{-1}$. In calculations of the osmotic pressure and the ion activity derivative, the temperature was set to $T = 298$~K, whereas in all other cases $T = 300$~K. A system pressure of 1~atm was maintained using a Monte Carlo barostat \cite{1995-MC-barostat1,2004-MC-barostat2}. Covalent X-H bonds (where X is any atom) and the H-O-H angles of water molecules were rigidly constrained. The integration time step was 2~fs.

The systems for osmotic pressure calculations were identical to those with the highest salt concentration used in Ref. \cite{2012-parametrization-DNA-ions}. For monatomic salts, the samples consisted of 300 ion pairs and 9,500 water molecules; in the case of lithium acetate, they comprised 200 cations, 200 acetate ions, and 6,000 water molecules. The simulation box dimensions were fixed along two axes at 60 \AA{} for monatomic salts and 50 \AA{} for lithium acetate. A barostat was applied only along the third axis. Along this axis, the salt ions were confined between two walls separated by 40 \AA{} for monatomic salts and 50 \AA{} for lithium acetate. Confinement was imposed using harmonic potentials $k(\min[0, z - z_l])^2$ and $k(\max[0, z - z_r])^2$, where $z_l$ and $z_r$ denote the positions of the left and right walls, respectively, and $k = 4.78$~kcal/(mol$\cdot$\AA$^2$).

We used the General Amber Force Field for organic molecules \cite{2004-General-Amber} to describe intramolecular interaction potentials for lithium DMP and lithium acetate (bond stretching, angle bending, and dihedral torsion terms were taken from the gaff2.dat file provided with AmberTools \cite{2023-AmberTools}). Non-bonded interaction parameters for atoms corresponded to their DNA force field counterparts (the parm10.dat file). Partial charges for DMP corresponded to the AMBER DNA force field family phosphate charges \cite{1995-cornell-DNA-charges}, with bridging oxygen atoms charges being an average between O3' and O5', and the terminal carbons charges being an average between C3' and C5'. For the acetate ion, we adopted partial charges provided in the GeoStd library \cite{2026-acetate-charges,acetate-charges-site}. In the case of the Madrid-2019 force field, charge scaling for the DMP molecule was applied to the PO$_4$ group following the procedure described in \cite{2025-Puyo-Fourtine-DNA-ECC-OL15}, where the charges of the non-bridging oxygen atoms were fixed at $-0.7~e$. For the acetate ion, charge scaling was applied to the CO$_2$ group with the charges of the oxygen atoms fixed at $-0.7~e$.

The DMP systems contained 26 DMP molecules, 416 LiCl ion pairs, and 6,562 water molecules in a cubic simulation box. The DNA systems, also placed in a cubic box, contained 123 KCl ion pairs and 66,734 water molecules for the 0.1~M KCl solution; 5,428 LiCl ion pairs and 60,565 water molecules for the 4.4~M LiCl solution; and 9,667 LiCl ion pairs and 55,968 water molecules for the 7.7~M LiCl solution. The B form of the DNA duplex was generated using the code developed by D.~Case's group \cite{D-Case-site} (structure ID 'lbdna').

Initially, ions were placed at random positions no closer than 3~\AA{} from DNA atoms and other ions. For osmotic pressure calculations, ions were generated only within the corresponding subcell. Randomly oriented water molecules were distributed randomly throughout the simulation box such that oxygen atoms were no closer than 2.5~\AA{} from any other atom in the system. Atomic coordinates were adjusted via energy minimization using the \texttt{minimizeEnergy} method of the OpenMM package with a limit of 500 steps. Subsequently, we carried out a simulation with the ions heated to an elevated temperature (500~K) for 1~ns, followed by gradual cooling to the water temperature over another 1~ns (a Nos\'e-Hoover thermostat \cite{2019-NHtherm} was used at this step). During the ion relaxation process, the DNA position was restrained to its initial configuration. Following ion relaxation, the production run was initiated, from which the first 5~ns in any case, as well as any additional interval required for DNA relaxation, were discarded. In each case, a trajectory of at least 100~ns was obtained for analysis.
\begin{acknowledgments}
\noindent
The research was carried out within the state assignment of Ministry of Science and Higher Education of the Russian Federation (No. 125012200613-9).
\end{acknowledgments}
\vspace{\baselineskip}
%\noindent
%The input files for the calculations described in Section~\ref{section-Methods-WHAM} with coordinates and parameters are available at https://github.com/strlnkv/DNA-AB-FreeEnergy.
\FloatBarrier
\bibliography{classical-ions}
\end{document}